\documentclass[preprint,12pt]{elsarticle}
\usepackage{lmodern}
\usepackage{microtype}
\usepackage{amssymb}
\usepackage{amsmath}
\usepackage{bm}
\usepackage{float}
\usepackage{booktabs}
\usepackage{multirow}
\usepackage{adjustbox}
\usepackage{placeins}
\usepackage{algorithm}
\usepackage{algpseudocode}
\usepackage{url}
\usepackage{cleveref}
\crefname{section}{Section}{Sections}
\crefname{subsection}{Section}{Sections}
\crefname{subsubsection}{Section}{Sections}
\crefname{figure}{Fig.}{Figs.}
\crefname{table}{Table}{Tables}
\crefname{equation}{Eq.}{Eqs.}
\crefname{algorithm}{Algorithm}{Algorithms}
\newcommand{\methodname}{SDCI}
\newcommand{\pct}{\,\%}

\journal{Materials \& Design}

\begin{document}

\begin{frontmatter}

\title{Accelerating elastoplastic property characterization under manufacturing-induced variability through stochastic inverse modeling of indentation data}

\author[asu]{Ridwan Olabiyi\corref{cor1}}
\ead{rolabiyi@asu.edu}
\author[nist]{Jordan Weaver}
\ead{jordan.weaver@nist.gov}
\author[ornl]{Patxi Fernandez-Zelaia}
\ead{fernandezzep@ornl.gov}
\author[asu]{Ashif Iquebal}
\ead{aiquebal@asu.edu}

\cortext[cor1]{Corresponding author. ORCID: 0009-0003-4720-2304}

\affiliation[asu]{organization={School of Computing and Augmented Intelligence, Arizona State University},
            addressline={699 S Mill Ave},
            city={Tempe},
            postcode={85281},
            state={AZ},
            country={USA}}

\affiliation[nist]{organization={National Institute of Standards and Technology},
            addressline={100 Bureau Drive},
            city={Gaithersburg},
            postcode={20899},
            state={MD},
            country={USA}}

\affiliation[ornl]{organization={Oak Ridge National Laboratory},
            addressline={1 Bethel Valley Road},
            city={Oak Ridge},
            postcode={37831},
            state={TN},
            country={USA}}

\begin{abstract}
Characterizing mechanical properties and their variability across manufacturing and processing conditions is critical for robust design and qualification, yet conventional tensile testing is destructive, material-intensive, and too slow to scale to the many specimens that manufacturing-induced variability demands. We propose a stochastic data-consistent inverse (\methodname) approach that accelerates this characterization by recovering distributions of elastoplastic properties (Young's modulus, yield strength, and strain hardening exponent) from instrumented indentation data. The approach treats local properties as random variables and accounts for measurement noise, so within-condition and between-condition variability are recovered, not just averages. We validate it on synthetic data with known reference distributions and on Al-6061 under five aging conditions, and benchmark it against six alternative inverse methods. In the synthetic study, Kullback--Leibler divergence remains below 0.62 for all three properties under 10\pct{} noise. In the experiments, recovered mean properties deviate from tensile results by 3.1\pct, 2.3\pct, and 1.7\pct{} for Young's modulus, yield strength, and hardening exponent, and the recovered distributions capture the aging-induced loss of yield strength and of its site-to-site spread. Because indentation is minimally destructive and the inversion is computationally efficient, \methodname{} makes high-throughput characterization of variable materials practical.
\end{abstract}

\begin{keyword}
Instrumented indentation \sep Power-law hardening \sep Stochastic inverse problem \sep Data-consistent inversion \sep Uncertainty quantification \sep Experimental design \sep Additive manufacturing
\end{keyword}

\end{frontmatter}

\section{Introduction}
\label{sec:intro}

Qualification and certification (Q\&C) are essential for the adoption of emerging manufacturing technologies such as additive manufacturing (AM) in safety-critical applications including aerospace, defense, and energy applications~\cite{seifi2016overview, seifi2017progress, gorelik2017additive, dordlofva2017qualification}. A central outcome of Q\&C is the establishment of material allowables which are statistically derived property values that engineers use to set structural margins and support certification decisions for reliable and repeatable structural design~\cite{seifi2016overview, mmpds2022, lewandowski2016metal}. Such allowables are particularly critical for AM because of the significant part-to-part variability arising from process stochasticity, including variations in machine behavior, powder feedstock, and thermal history~\cite{salzbrenner2017high, frazier2014metal}. The layer-by-layer fabrication process is governed by numerous interacting process variables, including thermal history, solidification behavior, and defect formation, each of which varies spatially within a build and leaves behind a spatially varying microstructure. The resulting property variability is therefore a defining characteristic of the process itself rather than an experimental artifact~\cite{lewandowski2016metal}. Because these process variables interact with component geometry, the variability observed in a simple test coupon may not fully represent the variability present within a component of more complex geometry. Although AM provides a particularly consequential example, the underlying characterization challenge is broader. Any manufacturing or post-processing route that produces spatially varying or condition-dependent material properties requires methods capable of resolving property distributions rather than only average values.

Establishing these material allowables requires characterizing the underlying variability in material properties rather than simply estimating their average values from a few specimens. This characterization is traditionally accomplished through a rigorous qualification campaign in which material is fabricated under a fixed process condition and then tested extensively across multiple builds, machines, and powder feedstock lots~\cite{seifi2016overview, mmpds2022}. While this approach provides the statistical rigor required for certification, it also makes allowables development one of the most expensive and time-consuming stages of qualifying a new AM process. Uniaxial tensile testing~\cite{astmE8}, the workhorse of mechanical property characterization, illustrates the burden. Specimen preparation and destructive testing campaigns require weeks for a single processing condition and months when a broader range of processing conditions is characterized, and material consumption grows prohibitively as the number of builds, locations, and processing parameters under study increases~\cite{seifi2016overview, lewandowski2016metal}. The destructive nature of the test further renders it inapplicable to finished components, prototype builds, and in-service parts, which are the cases in which the geometric freedom of AM is most valuable. These limitations motivate characterization techniques that are fast and material-efficient enough to accelerate the exploration of processing conditions while still allowing reliable estimation of the property variability that allowables development demands.

Instrumented indentation has emerged as one of the most promising alternative characterization techniques owing to its speed, low cost, and minimally destructive and readily automated operation~\cite{oliver2004measurement, pathak2015spherical, weaver2016high}. High-throughput spherical indentation has been used to map process--property relationships in thermally graded Al-6061~\cite{weaver2016high}, to characterize Ti-6Al-4V across length scales~\cite{weaver2016mechanical}, and to screen 60 combinations of laser powder bed fusion process parameters for nickel superalloy 625 on a single combinatorial build~\cite{weaver2021demonstration}. Modern instrumented systems equipped with high-resolution load and displacement sensors extend indentation beyond simple hardness measurement to the extraction of full elastoplastic properties by using the loading and unloading response to infer elastoplastic constitutive parameters~\cite{tabor2000hardness, oliver1992improved}. Measurements can be collected at scale from a single coupon within hours while preserving the integrity of the component, and each measurement captures the local mechanical response of the material at the indentation site, making the technique attractive for AM materials where local microstructural differences translate into local property differences. When multiple indentations are performed across specimens, the collection of load-displacement responses therefore reflects the site-to-site variation in mechanical response, which is the variability that allowables development aims to quantify.

Research on indentation-based property extraction has progressed from empirical hardness correlations to deterministic inverse mappings and, more recently, to uncertainty-aware formulations. Tabor related hardness to uniaxial flow stress, whereas Oliver and Pharr established the modern load--displacement analysis used to extract modulus and hardness~\cite{tabor2000hardness, oliver1992improved}. Dao et al.~\cite{dao2001computational} subsequently advanced the extraction of mechanical properties from measured indentation responses by constructing dimensionless functions from finite element simulations. These functions map characteristic parameters of the load--displacement curve to the elastoplastic properties of the indented material. Their closed-form correlations made property extraction fast and reproducible and remain widely used. Because the correlations were fitted to a finite simulation database for a specific indenter geometry, however, their deterministic equations are not generalizable beyond the data on which they were determined~\cite{cheng2004scaling}. Machine learning methods were subsequently introduced to relax this restriction, and Lu et al.~\cite{lu2020extraction} trained deep neural networks on large simulation databases and demonstrated substantially improved accuracy over the empirical correlations, and subsequent work extended the idea to neural-Kriging hybrids~\cite{ghanbari2022improvement}, convolutional networks~\cite{park2023deep}, and recurrent networks for anisotropic behavior~\cite{jeong2022deep}. Although these methods improved the scope and accuracy of property extraction, they map each measurement to a single property estimate, so repeated measurements on a heterogeneous material yield a set of point estimates whose statistical interpretation remains unclear.

Bayesian methods partially addressed this gap by framing property extraction as a statistical inference problem. Fernandez-Zelaia et al.~\cite{fernandez2018estimating} demonstrated Bayesian calibration with Markov chain Monte Carlo (MCMC) sampling for spherical indentation, inferring the parameters of perfectly plastic and power-law hardening constitutive laws for Al-6061 and producing posterior distributions that quantify the uncertainty introduced by measurement noise and limited data. Later work incorporated residual imprint imaging and refined uncertainty quantification~\cite{wang2021bayesian, wang2021inverse}. These contributions made uncertainty quantification a standard part of indentation analysis. Standard Bayesian inference, however, treats the unknown properties as fixed quantities and attributes all observed scatter to epistemic sources such as measurement noise and model inadequacy. Because independent measurements contribute multiplicatively to the likelihood, each additional observation strengthens the evidence for a single parameter value. Consequently, the posterior variance decreases approximately in inverse proportion to the number of observations until the posterior concentrates near the maximum likelihood estimate in the infinite data limit. This behavior is appropriate when one true property value underlies the data. However, this fixed-parameter assumption is inappropriate for materials with physically real site-to-site property variability, of which heterogeneous AM materials are a prominent example, because such variability persists regardless of how many measurements are collected. Consequently, Bayesian approaches systematically underestimate the true spread of property values by interpreting physically real variability as reducible uncertainty.

For AM components, and more generally for manufactured materials with inherent property variability, the observed scatter in indentation measurements reflects both inherent property variability and measurement noise, and neither deterministic point estimation nor standard Bayesian inference recovers the property distribution that these two sources jointly produce. The data-consistent inversion approach introduced by Tran and Wildey~\cite{tran2021solving} and further developed by Butler et al.~\cite{butler2018combining} under the name consistent Bayesian (CB) formulation takes a different approach. It seeks a probability distribution over the material inputs whose push-forward through the forward model matches the observed output distribution, explicitly treating the quantities of interest as inherently random rather than fixed but unknown. However, CB inference attributes all the observed variability in the indentation response to intrinsic variability in the material properties. Without an explicit model of measurement noise, CB may therefore overestimate the intrinsic material variability and produce overly conservative material allowables. Standard Bayesian inference underestimates property variability by treating all scatter as noise, whereas the noise-free CB formulation overestimates it by treating all scatter as material variability.

In this paper, we propose a stochastic data-consistent inversion (SDCI) approach that addresses this gap by incorporating a measurement noise model into a data-consistent formulation for indentation-based elastoplastic characterization, thereby separating measurement-induced variation from inherent material variability. Each indentation site is modeled as a draw from an unknown distribution of elastoplastic properties, and the resulting distribution of predicted indentation parameters is compared with the empirical parameter distribution after accounting for measurement noise. With this formulation, the behavior of SDCI differs from that of standard Bayesian inference. When measurement noise is the only source of variability, SDCI concentrates around the true property value, similar to standard Bayesian inference. When inherent material variability is present, however, SDCI preserves the distributional spread that standard Bayesian inference collapses toward a point estimate. This ability to preserve the distributional spread that is consistent with the true aleatory variability, even as data accumulate, makes SDCI well suited to characterizing manufacturing-induced property variability, including in AM components, where the observed property spread is physically real.

We validate the proposed approach by assessing its ability to infer elastoplastic property distributions from indentation measurements and to reproduce independently measured property variability. The validation comprises synthetic and experimental studies. In the synthetic studies, observations are generated from known property distributions under controlled noise, allowing the recovered distributions to be compared directly with exact references. The experimental studies use Al-6061 aluminum subjected to five heat-treatment conditions, in which the aging temperature, as the process parameter, varies from the as-received T6 condition to aging at 413\,\textdegree C, with uniaxial tensile tests providing the reference property distributions. Al-6061 was selected because its precipitation-strengthened microstructure exhibits well-documented sensitivity to thermal treatment, with the size and coherency of the Mg$_2$Si precipitates setting both the strength and the hardening behavior~\cite{edwards1998precipitation, ozturk2010influence}, which provides established expectations for property evolution. Although the experimental material is conventionally processed rather than additively manufactured, the five controlled thermal conditions provide a well-characterized testbed for assessing whether SDCI can recover the property distributions produced by different processing conditions before direct deployment to AM builds. We further benchmark SDCI against six alternative inverse methods representing the major classes of approaches reported in the literature. Finally, we quantify its sensitivity to noise level, prior specification, and sample size through ablation studies and use a three-scenario uncertainty decomposition to demonstrate how it differs from standard Bayesian inference.

The remainder of the paper is organized as follows. \Cref{sec:literature} reviews related work on property characterization from indentation data, \Cref{sec:methodology} develops the forward and inverse models and their computational implementation, and \Cref{sec:results} presents the validation results. \Cref{sec:ablation_summary} summarizes the ablation results, which are detailed in Section~S1 of the Supplementary Material. \Cref{sec:discussion} discusses the effect of aging temperature on the inferred property distributions and the effect of prior specification and data scarcity on the inference. Finally, \Cref{sec:conclusions} summarizes the key contributions and outlines directions for future research.

\section{Literature review}
\label{sec:literature}

Indentation-based mechanical-property characterization has progressed from empirical hardness correlations to inverse methods that use the full instrumented load--displacement response. Foundational work by Tabor~\cite{tabor2000hardness} established empirical relationships between indentation hardness and uniaxial stress--strain behavior. In particular, Tabor introduced a constraint factor of approximately 2.8 relating indentation hardness to uniaxial flow stress, thereby accounting empirically for the multiaxial stress state beneath the indenter. These relationships provided a practical link between a local indentation measurement and bulk plastic response and formed the basis for subsequent efforts to recover constitutive properties from indentation data.
Building on this foundation, Oliver and Pharr~\cite{oliver1992improved} developed what became the commonly accepted approach for extracting elastic modulus and hardness from instrumented indentation measurements. Their method uses the initial unloading segment of the load--displacement curve to estimate contact stiffness and contact area, from which modulus and hardness are obtained. The approach transformed indentation into a reproducible quantitative characterization technique, but it still produces a point estimate from each test and does not provide a representation of property variability across heterogeneous materials. More recent empirical approaches have attempted to extract additional mechanical properties beyond hardness and modulus. Dao et al.~\cite{dao2001computational} derived dimensionless correlations between elastoplastic properties and indentation parameters such as loading curvature, initial unloading slope, and work ratios. Although these correlations enabled rapid estimation of yield strength and strain-hardening behavior, they were calibrated using finite simulation databases for limited indentation configurations. Their accuracy and generalizability are therefore constrained by the parameter ranges, constitutive assumptions, and indenter geometries used during calibration~\cite{cheng2004scaling}.

Machine-learning methods were introduced to represent the nonlinear inverse relationship between indentation responses and material properties without requiring a closed-form correlation. Lu et al.~\cite{lu2020extraction} trained deep neural networks on simulated indentation data to recover elastoplastic properties and demonstrated substantially greater predictive accuracy than traditional empirical methods. Subsequent studies broadened the range of learning architectures and target properties. Ghanbari and Mahmoudi~\cite{ghanbari2022improvement} combined neural networks with Kriging models for the estimation of residual stress and mechanical properties, Lee et al.~\cite{lee2019investigation} investigated artificial neural networks for predicting nanomechanical properties across different materials, Park et al.~\cite{park2023deep} used convolutional neural networks for polymer characterization, and Jeong et al.~\cite{jeong2022deep} developed recurrent-network approaches for anisotropic material behavior. Pile-up topography has also been combined with the load--displacement curve to improve the identification of elastoplastic properties~\cite{goto2020inverse}, and physics-informed neural networks have been applied to spherical indentation problems~\cite{marimuthu2023physics}. Collectively, these studies show that flexible learning models can approximate complex indentation--property mappings and reduce the prediction errors associated with empirical equations. Despite their predictive advantages, most machine-learning approaches formulate indentation inversion as a deterministic regression problem. A measured response is mapped to a single property vector, and uncertainty is commonly represented through prediction errors, confidence intervals, or repeated point estimates. Such outputs do not, by themselves, distinguish uncertainty caused by limited data or measurement noise from real site-to-site material variability. This distinction is critical for materials with manufacturing-induced heterogeneity, including AM materials, because variations in thermal history, microstructure, and defect populations can produce aleatory property variability that persists even when the inverse model is accurate. Consequently, applying a deterministic inverse model to repeated indentations can produce a collection of point estimates, but it does not establish a probability model for the material-property distribution responsible for the observed response variability.

Bayesian inference introduced explicit uncertainty quantification into indentation-based property extraction. Fernandez-Zelaia et al.~\cite{fernandez2018estimating} used Bayesian calibration with Markov chain Monte Carlo sampling to infer the parameters of perfectly plastic and power-law hardening constitutive laws from spherical indentation stress--strain curves of Al-6061 and to quantify uncertainty arising from measurement noise and limited information. Wang et al.~\cite{wang2021bayesian} extended Bayesian indentation analysis by incorporating residual-imprint imaging to estimate anisotropic plasticity properties, whereas Wang and Wang~\cite{wang2021inverse} applied related inverse methods with uncertainty quantification. These studies represented an improvement over deterministic inversion because they propagated observational uncertainty into posterior distributions rather than reporting only best-fit parameter values. The interpretation of these posterior distributions, however, depends on how the unknown properties are modeled. Conventional Bayesian calibration assumes that all measurements share one unknown material-property vector and that the posterior represents epistemic uncertainty about that vector. As additional independent measurements enter the likelihood, posterior uncertainty contracts and the posterior concentrates around a single value. This behavior is appropriate when the material can be represented by one fixed property vector. It is not appropriate when repeated indentations sample locations with different properties, as occurs in heterogeneous manufactured materials and is especially relevant to AM materials. In that setting, the observed variability is part of the material response rather than uncertainty that should vanish with additional data, and Bayesian inference can therefore underestimate the true property distribution. The same distinction between aleatoric material variability and epistemic uncertainty has been emphasized in data-driven studies of AM materials~\cite{chernyavsky2023machine}.

Data-consistent inversion provides a different formulation of the inverse problem. Tran and Wildey~\cite{tran2021solving} developed a method for recovering probability distributions over model inputs whose push-forward through a forward model matches an observed output distribution. Rather than seeking a single fixed but unknown parameter vector, the method treats the quantities of interest as inherently stochastic and uses the observed response distribution as the target distribution. Butler et al.~\cite{butler2018combining} further developed the consistent Bayesian formulation by combining push-forward measures with Bayes' rule to construct input distributions that are consistent with the observed data distribution. This distribution-to-distribution perspective is well suited to characterizing manufacturing-induced variability, including in AM, because it directly targets the population of local material properties that produces the measured variability.
When applied without an explicit measurement noise model, however, the CB formulation attributes all spread in the observed indentation parameters to variation in the material properties. Measurement noise is then absorbed into the inferred property distribution, and the intrinsic material variability is overestimated. The SDCI approach developed in the present work addresses this limitation by representing measurement noise explicitly within the data-consistent formulation, thereby separating measurement-induced variation from inherent property variability.

Al-6061 provides a useful experimental system for evaluating this distinction because its precipitation-strengthening mechanisms and response to thermal processing are well documented~\cite{edwards1998precipitation, marioara2006post}. Its mechanical properties are governed primarily by the size, distribution, and coherency of $\text{Mg}_2\text{Si}$ precipitates, which evolve systematically with solution treatment and aging conditions. Ozturk et al.~\cite{ozturk2010influence} and Buha et al.~\cite{buha2007secondary} documented corresponding changes in strength and ductility across aging treatments. These established process--structure--property relationships provide physically interpretable expectations for how the property distributions should change across thermal conditions and make Al-6061 an appropriate validation material for the proposed method. Although these specimens are not additively manufactured, the aging temperature acts as a single process parameter that produces systematic changes in microstructure and properties, and the heat treatments therefore provide a tractable experimental testbed for a methodology ultimately intended to address more complex manufacturing-induced variability, including that encountered in AM.

The need for such methods is reinforced by the growing use of high-throughput experiments to explore large process parameter spaces. Weaver et al.~\cite{weaver2016high} demonstrated spherical microindentation for rapid investigation of process--property relationships in thermally graded Al-6061 specimens, showing that many local measurements can efficiently resolve changes across processing conditions. However, high-throughput measurement alone does not determine how much of the observed variability reflects material heterogeneity rather than measurement noise, nor does conventional point estimation produce the distributions required for qualification and material-allowable development. The present work addresses these gaps through a noise-aware SDCI formulation, which is evaluated across five Al-6061 heat-treatment conditions, and benchmarks its distributional recovery against six alternative inverse methods.

\section{Methodology}
\label{sec:methodology}

Instrumented indentation provides an indirect observation of local elastoplastic behavior. The measured load-displacement response is governed by the underlying material properties while also reflecting site-to-site heterogeneity and measurement noise. The methodology represents this relationship through a forward model that links elastoplastic properties to indentation parameters (\Cref{sec:forward_modeling}) and an SDCI inverse formulation that identifies the property distribution consistent with the distribution of the observed parameters (\Cref{sec:inverse_modeling}). A validated surrogate, physically admissible prior, nonparametric density estimates, and posterior sampling make this distributional inverse problem computationally tractable (\Cref{sec:sdci_implementation}). Central to this formulation is the physical relationship between the constitutive properties and the measured indentation response, which is formalized by the forward model.

\subsection{Forward model}
\label{sec:forward_modeling}

The forward model maps the elastoplastic properties of a material to its response under spherical indentation. Evaluating this map for a given material requires solving the elastoplastic contact problem, which admits no closed-form analytical solution because of the complex three-dimensional stress state between the indenter tip and the workpiece, the evolving contact geometry, and the nonlinear constitutive response of the material. Finite element (FE) simulation provides the necessary numerical solution, and a data-driven surrogate trained on a designed set of FE simulations later replaces the costly simulator wherever repeated evaluations are needed.

\subsubsection*{Constitutive relationship}
\label{sec:constitutive}

The inputs to the forward model are three elastoplastic properties that collectively govern the quasi-static stress-strain behavior of an isotropic engineering material, namely Young's modulus~$E$, yield strength~$\sigma_y$, and strain hardening exponent~$n$. This three-parameter characterization provides a minimal yet sufficient description of the elastoplastic response for the class of materials studied. The Young's modulus governs elastic stiffness and defines the reversible portion of deformation, the yield strength determines the onset of plastic flow and establishes the stress level at which irreversible deformation begins, while the strain hardening exponent controls the rate at which the flow stress increases during continued plastic deformation. Including all three enables the forward model to capture the full load-displacement signature of a material, from initial elastic loading through the transition to plastic flow and into the strain-hardened regime. Poisson's ratio~$\nu$ is treated as a known constant (e.g., $\nu = 0.33$ for Al-6061) because indentation response is weakly sensitive to it across the range of values observed in engineering materials~\cite{dao2001computational}, and its inclusion as an unknown would introduce an additional degree of freedom without meaningful improvement in the recovery.

\begin{figure}[H]
    \centering
    \includegraphics[width=0.9\textwidth]{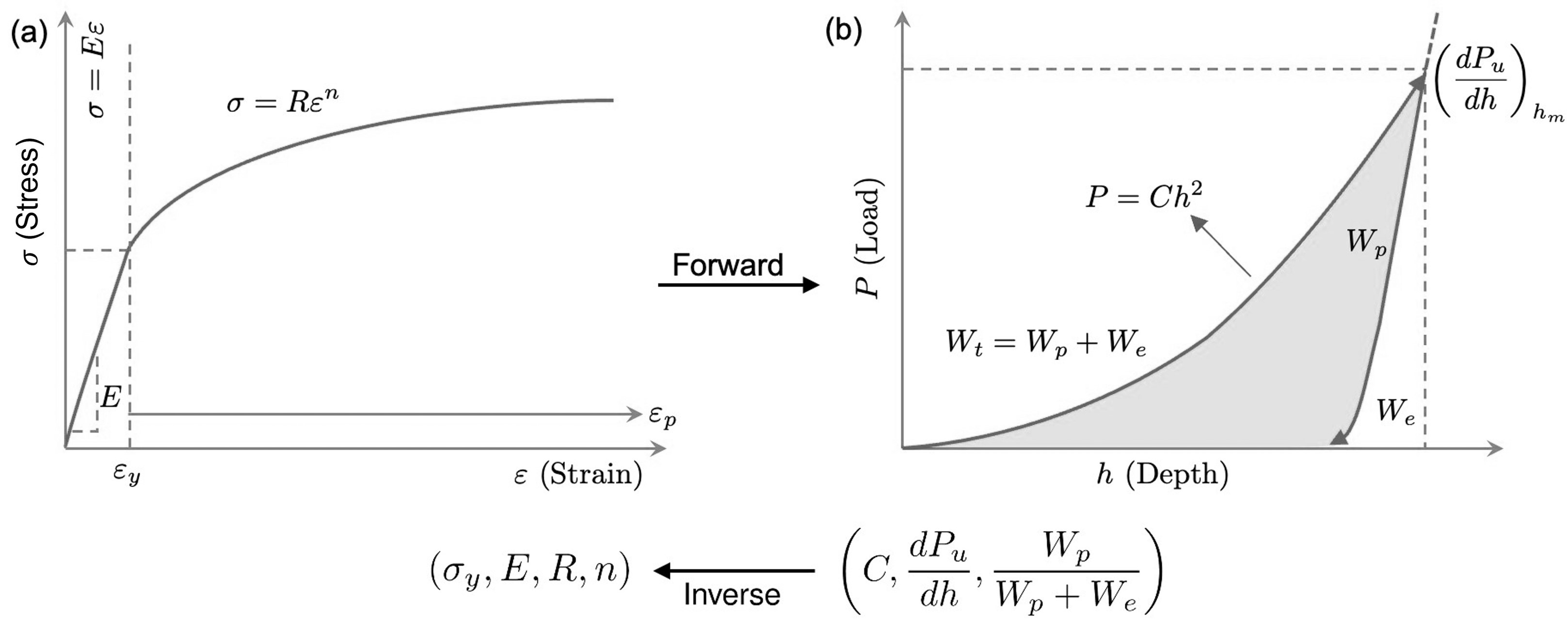}
    \caption{(a)~Stress-strain profile showing the three elastoplastic properties
    $(E, \sigma_y, n)$ that define the constitutive response. (b)~Indentation load-displacement
    profile showing the three indentation parameters $(C, dP/dh, W_p/W_t)$ extracted from
    the response.}
    \label{fig:Fig2}
\end{figure}

The mechanical response under quasi-static loading is characterized by an elastic regime governed by Hooke's law and a post-yield regime described by a power-law isotropic hardening rule. The complete constitutive relationship is written as
\begin{equation}
\sigma = \begin{cases}
E\varepsilon & \text{for } \sigma \leq \sigma_y, \\[4pt]
\sigma_y \left(1 + \dfrac{E}{\sigma_y}\varepsilon_p\right)^{\!n} & \text{for } \sigma > \sigma_y,
\end{cases}
\label{eq:constitutive}
\end{equation}
where $\sigma$ is the true stress, $\varepsilon$ is the true strain, $\varepsilon_p$ is the true plastic strain, and the continuity condition at the elastic-to-plastic transition requires $\sigma_y = E\varepsilon_y$, with $\varepsilon_y$ denoting the yield strain. The power-law form is widely adopted for metallic materials because it captures the essential feature of monotonic strain hardening with a single exponent while remaining analytically tractable for dimensional analysis and physically interpretable in terms of dislocation accumulation mechanisms~\cite{dao2001computational}. It is noted that Fernandez-Zelaia et al.~\cite{fernandez2018estimating} employed the related power-law form $\sigma = \sigma_o + K\varepsilon_p^{\,n}$ for the same Al-6061 material, in which the hardening coefficient~$K$ is an independent parameter. In \Cref{eq:constitutive}, the hardening coefficient is determined by $E$ and $\sigma_y$ through the continuity condition at yield, so that the post-yield response depends only on $\sigma_y$ and $n$, and the triplet $(E, \sigma_y, n)$ fully defines the stress--strain curve of each material state. \Cref{fig:Fig2}(a) illustrates the three parameters on a representative stress-strain~curve.

\subsubsection*{Indentation response and parameter extraction}
\label{sec:indent_features}

The output of the forward model is the indentation load-displacement response, the continuous record of applied load $P$ against penetration depth $h$ produced when a material with properties $(E, \sigma_y, n)$ is indented. Working with the full curve is impractical for inference, so the load-displacement response is characterized by three indentation parameters that jointly capture its distinct regimes. The loading curvature~$C$ reflects flow resistance and hardening during loading, the initial unloading slope~$dP/dh$ captures elastic recovery upon unloading, and the plastic work ratio~$W_p/W_t$ characterizes the partition between elastic and plastic energy dissipation~\cite{dao2001computational, lu2020extraction, olabiyi2024characterization}. These parameters are established descriptors of the indentation response and jointly encode the information needed to relate the response back to the constitutive behavior described in \Cref{eq:constitutive}. As shown later in the sensitivity analysis of \Cref{sec:surrogate_validation}, the three parameters differ markedly in their sensitivity to the constitutive parameters; these differences arise from the physics of the indentation cycle and shape the interpretation of the downstream results.

Under spherical indentation, the elastic response of the indenter and specimen are combined into a reduced modulus
\begin{equation}
E^* = \left( \frac{1 - \nu^2}{E} + \frac{1 - \nu_i^2}{E_i} \right)^{-1},
\label{eq:reduced_modulus}
\end{equation}
where $E_i$ and $\nu_i$ are the elastic properties of the indenter. For the tungsten-carbide indenter used in this study, $E_i$ is sufficiently large that $E^* \approx E/(1-\nu^2)$ and indenter compliance is negligible. The loading curvature~$C$ is obtained by fitting Kick's law, $P = Ch^2$, to the initial loading segment, with the fitting range selected to capture the elastic-to-plastic transition while avoiding initial contact irregularities. The initial unloading slope~$dP/dh$ is evaluated at the maximum depth~$h_m$, where it reflects the effective contact stiffness at peak load, and is estimated by linear regression applied to the unloading data between 50\pct{} and 95\pct{} of the maximum load. The plastic work ratio is computed as $W_p/W_t = (W_t - W_e)/W_t$, where $W_t$ is the total work during loading and $W_e$ is the elastic work recovered during unloading. \Cref{fig:Fig2}(b) illustrates the extraction of these parameters from a representative load-displacement curve.

For analysis, raw load-displacement data from FE simulations and from physical experiments are processed identically to extract the three parameters, ensuring that any systematic bias in parameter computation is common to both datasets and does not create spurious discrepancies when predicted and observed parameters are compared. Quality control procedures exclude measurements exhibiting irregular loading-unloading behavior or incomplete unloading segments, and a zero-point correction is applied to determine the true contact point before parameter extraction.

\subsubsection{Finite element model}
\label{sec:fem}

\begin{figure}[!htbp]
    \centering
    \includegraphics[width=\linewidth]{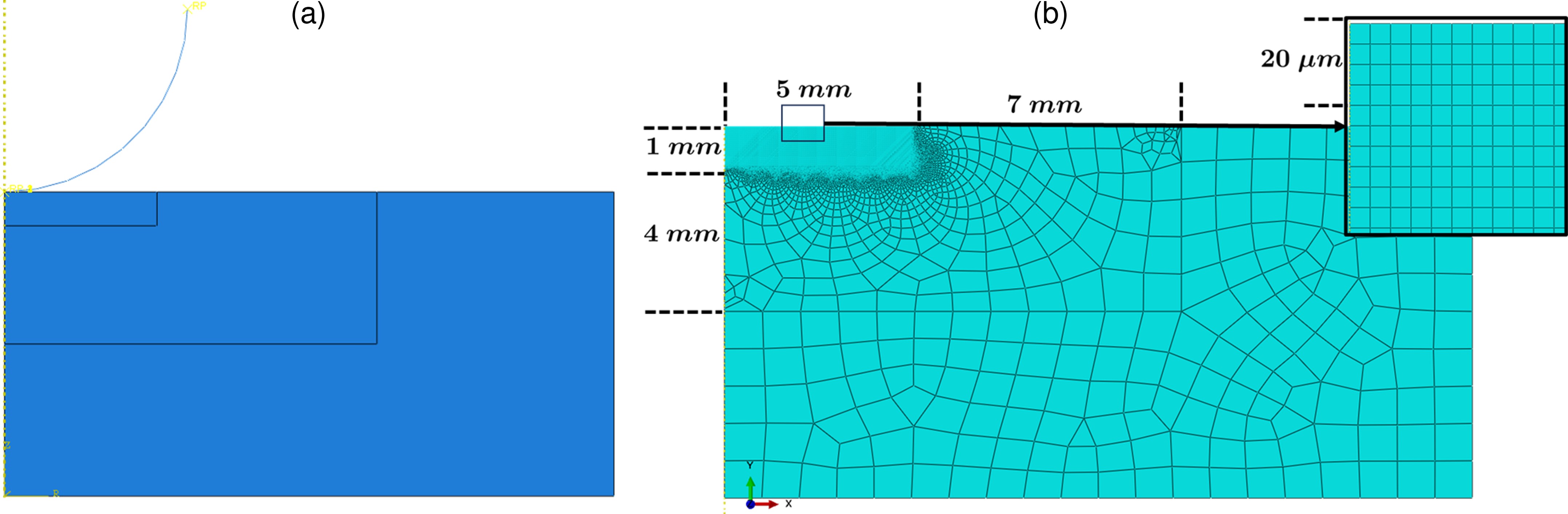}
    \caption{(a)~Axisymmetric assembly of the spherical indentation model. (b)~Finite element
    mesh with refined elements in the contact zone, transitioning to coarser elements toward
    the boundaries.}
    \label{fig:mesh}
\end{figure}

Because no closed-form solution exists for the indentation of an elastic-plastic solid with power-law hardening, the property-to-response relationship is established through FE simulation. A two-dimensional axisymmetric FE model was developed in ABAQUS/CAE~2023. The axisymmetric formulation exploits the radial symmetry of spherical indentation to reduce computational cost while maintaining accuracy in capturing the three-dimensional stress state beneath the indenter. \Cref{fig:mesh} shows the assembly and mesh.

The indenter was modeled as an analytical rigid sphere with radius 6.35\,mm, matching the geometry of the tungsten-carbide tip used in the corresponding Al-6061 indentation experiments. The rigid body assumption is justified by the significantly higher stiffness of the tungsten-carbide indenter relative to the aluminum specimen. The specimen geometry consisted of a 10\,mm~$\times$~20\,mm rectangular domain in the $r$-$z$ plane, with dimensions selected through convergence studies to satisfy the criterion that domain boundaries exceed ten times the maximum contact radius~\cite{fischer2002new}, ensuring boundary effects do not influence the indentation response.
The mesh employed approximately 70,900 four-node bilinear axisymmetric quadrilateral (CAX4) elements with local refinement in the contact zone. Elements near the contact surface are approximately 5\,$\mu$m in size, transitioning through structured biasing to (20 to 500)\,$\mu$m in the mid-region and 1\,mm at the outer boundaries, providing the spatial resolution needed to capture steep stress and strain gradients within the subsurface contact region. Contact between the indenter and specimen was modeled using the surface-to-surface formulation with finite sliding and penalty enforcement. Frictionless contact was assumed, consistent with Hertzian theory and polished surface conditions. Loading was applied through displacement control with partial unloading segments at 25\pct, 50\pct, and 75\pct{} of the maximum depth~\cite{kalidindi2008determination}. Mesh convergence was verified until changes in the load-displacement response were less than 0.5\pct.

\subsection{Inverse model}
\label{sec:inverse_modeling}

With the forward model established, the inverse model infers the elastoplastic properties of the tested material from a set of observed indentation measurements. Unlike conventional inverse methods, which seek a single unknown quantity of interest, the proposed SDCI approach aims to infer the entire elastoplastic property distribution responsible for the observed variability in the indentation responses. This requires a formulation that explicitly represents both sources of observed variability including the inherent material-property heterogeneity and measurement noise from the instrumented indentation system.

\subsubsection*{Data-generating process}
\label{sec:data_gen}

Variability in the observed indentation parameters arises from two distinct sources. The first is the inherent variability in the elastoplastic properties of the material, arising from microstructural heterogeneity, local variations in precipitate distribution, and processing-induced gradients. This source is termed \emph{input variability}. It is aleatory and reflects the physical reality that properties at different indentation sites are inherently different from one another. The second source is measurement noise introduced by the instrumented indentation system, which is \emph{epistemic} in the sense that it could in principle be reduced with improved instrumentation. Distinguishing between these two sources is essential because aleatory input variability should be preserved in the recovered posterior, being the primary quantity of interest for characterization, while epistemic measurement noise should be filtered out rather than absorbed into the inferred property distribution. We begin by considering the elastoplastic properties of interest as a random vector.

Let $\bm\lambda = (E, \sigma_y, n) \in \Lambda$ denote a realization of the elastoplastic properties at a given indentation site, distributed according to an unknown probability measure $\mu_\Lambda^*$, where $\Lambda$ denotes the space of admissible property vectors. The observed parameter vector~$\mathbf{y}$ is modeled~as
\begin{equation}
    \mathbf{y} = \widehat{\mathcal{Q}}(\bm\lambda) + \bm\varepsilon, \qquad
    \bm\lambda \sim \mu_\Lambda^*, \qquad
    \bm\varepsilon \sim \mathcal{N}(\bm 0, \bm\Sigma_\varepsilon),
    \label{eq:data_gen}
\end{equation}
where $\widehat{\mathcal{Q}}$ denotes the surrogate approximation of the FE forward map constructed and validated in \Cref{sec:surrogate}. The term $\bm\varepsilon$ denotes the measurement error of the instrumented indentation system. It is modeled as zero-mean Gaussian noise with diagonal covariance $\bm\Sigma_\varepsilon$ and is independent of $\bm\lambda$, so each observed parameter equals the value predicted by the forward model plus a random error drawn independently for that measurement. A dataset of $k$ measurements, $\mathcal{D} = \{\mathbf{y}_1, \ldots, \mathbf{y}_k\}$, from the same heat-treatment condition comprises $k$ independent realizations of this data-generating process. Accordingly, the variability in $\mathcal{D}$ consists of two contributions, the input variability propagated through the forward model and the measurement error. Since $\bm\varepsilon$ is independent of $\bm\lambda$, the variance of each parameter $j$ can be decomposed using the law of total variance as
\begin{equation}
    \operatorname{Var}[y_j] = \operatorname{Var}_{\bm\lambda}\!\left[\widehat{\mathcal{Q}}_j(\bm\lambda)\right] + \sigma_{\varepsilon,j}^2 ,
    \label{eq:variance_split}
\end{equation}
where the first term represents the material contribution, which depends on the spread of the property population and on the sensitivity of the parameter to the properties, and the second term represents the measurement contribution. The objective of SDCI is to recover the property population associated with the first term, while the second term is accounted for by the noise model.

\subsubsection{Stochastic data-consistent inversion}
\label{sec:sdci_formulation}

The SDCI formulation seeks the probability measure $\mu_\Lambda$ on the property space whose push-forward through the forward model, combined with the noise model as shown in \Cref{eq:data_gen}, reproduces the empirical distribution of the observations. Agreement between the two distributions is quantified with the Kullback--Leibler (KL) divergence, an information-theoretic measure of dissimilarity between probability distributions that equals zero if and only if the two distributions coincide almost everywhere and grows as one distribution places probability mass where the other has little. Minimizing the KL divergence between the predicted and observed parameter distributions therefore drives the recovered property distribution toward exact data-consistency. Formally, the target measure is
\begin{equation}
    \mu_\Lambda^* = \arg\min_{\mu_\Lambda} D_{\mathrm{KL}}\!\left(
    \mu_{\widehat{\mathcal{Q}}(\Lambda)} \,\big\|\, \mu_\mathcal{D}\right),
    \label{eq:kl_objective}
\end{equation}
where $\mu_{\widehat{\mathcal{Q}}(\Lambda)}$ denotes the push-forward of $\mu_\Lambda$ through the surrogate forward map and $\mu_\mathcal{D}$ denotes the distribution of the observed parameters.
Following the data-consistent construction of Butler et al.~\cite{butler2018combining}, the density that minimizes \Cref{eq:kl_objective} has a closed-form expression once a prior density $\pi_\Lambda(\bm\lambda)$ is specified. The resulting posterior density is given by
\begin{equation}
    \pi_\Lambda(\bm\lambda \mid \mathcal{D}) = \pi_\Lambda(\bm\lambda) \times
    \frac{\pi_\mathcal{D}\!\left(\widehat{\mathcal{Q}}(\bm\lambda)\right)}
    {\pi_{\widehat{\mathcal{Q}}}\!\left(\widehat{\mathcal{Q}}(\bm\lambda)\right)},
    \label{eq:posterior}
\end{equation}
where $\pi_\mathcal{D}$ is the density of the observed parameters and $\pi_{\widehat{\mathcal{Q}}}$ is the push-forward density of the prior through the forward map. The posterior in \Cref{eq:posterior} can be interpreted as follows. A candidate property vector $\bm\lambda$ is first mapped to its predicted parameters $\widehat{\mathcal{Q}}(\bm\lambda)$. If parameter values like these occur more frequently among the observations than they would under the prior alone, the likelihood ratio $(\pi_\mathcal{D}/\pi_{\widehat{\mathcal{Q}}})$ exceeds one and the posterior up-weights $\bm\lambda$. However, if such values are rarer in the observations than the prior predicts, the posterior down-weights it. The density ratio thus reweights the prior exactly enough that the push-forward of the posterior matches the distribution of the observed parameters, a consistency property that Butler et al.~\cite{butler2018combining} establish rigorously. Because the observed parameters in \Cref{eq:data_gen} include the measurement error term, the recovered posterior spread reflects only the portion of the observed variability attributable to input variability, with the measurement contribution accounted for by the noise model rather than absorbed into the property~distribution.

The formulation above defines the target property distribution and explains how observed parameter variability is separated into material and measurement contributions. Its practical evaluation requires four computational components. This includes an efficient and validated approximation of the FE forward map, prior over admissible properties, numerical estimates of the observed and prior push-forward densities, and a sampling procedure for approximating the posterior distribution. These components are presented next.

\subsection{Computational implementation of SDCI}
\label{sec:sdci_implementation}

This subsection translates the SDCI formulation into an implementable procedure. We first construct and validate the surrogate forward model used for repeated property-to-parameter evaluations. We then specify the prior distribution, estimate the densities required by the data-consistent ratio, and generate posterior samples through rejection sampling.

\subsubsection{Design of the simulation experiment and surrogate model}
\label{sec:surrogate}
\label{sec:surrogate_validation}

Each FE evaluation is computationally expensive, yet the inverse analysis developed in \Cref{sec:inverse_modeling} requires approximately $10^4$ to $10^5$ forward-model evaluations. We overcome this limitation by replacing the costly FE simulator with a data-driven surrogate model trained on a designed set of FE simulations. Once trained, the surrogate evaluates the forward map at negligible cost, on the order of $10^{-4}$~seconds per call, which satisfies the throughput requirement of the sampling-based inference.
To generate the training data, an experimental design over Young's modulus, yield strength, and strain hardening exponent was considered. A Latin hypercube sampling (LHS) design with maximin distance criterion was employed to generate 200 design points $(E, \sigma_y, n)$ well-distributed across the three-dimensional property space, spanning $E \in [10, 210]$\,GPa, $\sigma_y \in [30, 350]$\,MPa, and $n \in [0, 0.5]$. These ranges encompass values reported for AM and conventionally processed engineering materials~\cite{dao2001computational} and are intentionally broad to ensure surrogate generalizability beyond the specific Al-6061 conditions studied here. The maximin design ensures that the 200 training points are well-spread throughout the property space, avoiding clustering and providing uniform coverage in all three dimensions. The selected design size exceeds the common practice of $10d$ design points in computer experiments, which corresponds to 30 points for $d = 3$, as well as the 40-point maximum projection design employed by Fernandez-Zelaia et al.~\cite{fernandez2018estimating} for a power-law hardening surrogate, which the authors described as fairly lean. For each design point, an FE simulation was performed and the three indentation parameters were extracted from the computed load-displacement~response.

Several candidate surrogate models were evaluated on the resulting 200 simulations, comprising random forest regression, multilayer perceptron (MLP) neural networks, support vector regression (SVR), Gaussian process regression, and ordinary decision trees. Each model was assessed by its $R^2$ per output parameter under a 20\pct{} held-out test split. Random forest regression achieved the strongest overall performance and was adopted as the surrogate model. Its ensemble structure produces well-calibrated, low-variance predictions in the limited-data regime typical of FE-based surrogate training, and its nonparametric character handles the strongly nonlinear input-output relationships without requiring explicit basis function specification.
Three separate random forest models were trained, one per output parameter, to predict $\widehat{C}(E,\sigma_y,n)$, $\widehat{dP/dh}(E,\sigma_y,n)$, and $\widehat{W_p/W_t}(E,\sigma_y,n)$ independently. Training three independent models rather than a single multi-output model enables separate hyperparameter tuning for each output and independent accuracy assessment, which is especially important because the three outputs differ substantially in predictability. Each forest comprised 600 decision trees grown using the classification and regression tree (CART) algorithm. Hyperparameters were optimized through 5-fold cross-validation, yielding a maximum tree depth of 20 levels, minimum samples per split of 5, minimum samples per leaf of 2, input variables per split of $\sqrt{3} \approx 2$, and bootstrap sampling enabled. In what follows, $\widehat{\mathcal{Q}}$ denotes the trained surrogate mapping an elastoplastic property vector to its three indentation parameters.

Any systematic bias in the forward approximation propagates directly into the recovered posteriors. The surrogate was therefore validated independently before conducting the inverse analyses so that subsequent discrepancies could be attributed to the inversion rather than to an inaccurate forward approximation. \Cref{tab:surrogate_validation} summarizes the assessment. The upper block reports the candidate-model comparison, and the lower block reports the Pearson ($r$) and Spearman ($\rho$) correlation coefficients between each indentation parameter and each elastoplastic input property across the 200 FE simulations.

\begin{table}[htbp]
\centering
\caption{Surrogate model assessment. The upper block compares candidate surrogate classes by
$R^2$ per indentation parameter on a 20\pct{} held-out test split, with the best value per parameter in
bold. Entries reported as $<0$ are negative $R^2$ values, which indicate predictions less accurate
than the mean of the held-out data. The lower block reports Pearson ($r$) and Spearman ($\rho$)
correlation coefficients between each parameter and each elastoplastic input property
across the 200 FE simulations, with entries satisfying $|r| > 0.40$ in bold. All table entries are
dimensionless ($R^2$, $r$, and $\rho$); units are omitted from the column headers accordingly.}
\label{tab:surrogate_validation}
\begin{tabular}{lccc}
\toprule
\multicolumn{4}{l}{\textit{Candidate surrogate comparison ($R^2$, 20\pct{} held-out split)}} \\
Model & $C$ & $dP/dh$ & $W_p/W_t$ \\
\midrule
\textbf{Random Forest} & \textbf{0.988} & 0.14 & \textbf{0.998} \\
Neural Network         & 0.985 & $<0$ & 0.996 \\
SVR                    & 0.978 & $<0$ & 0.985 \\
Gaussian Process       & 0.982 & $<0$ & 0.990 \\
Decision Tree          & 0.975 & \textbf{0.18} & 0.992 \\
\midrule
\multicolumn{4}{l}{\textit{Parameter-property correlations (Pearson $r$ / Spearman $\rho$)}} \\
Parameter & $n$ & $E$ & $\sigma_y$ \\
\midrule
$C$       & \textbf{0.76}\,/\,\textbf{0.73} & 0.19\,/\,0.17 & \textbf{0.57}\,/\,\textbf{0.54} \\
$dP/dh$   & 0.09\,/\,0.08 & 0.22\,/\,0.21 & 0.10\,/\,0.09 \\
$W_p/W_t$ & \textbf{0.84}\,/\,\textbf{0.81} & 0.16\,/\,0.14 & \textbf{0.68}\,/\,\textbf{0.65} \\
\bottomrule
\end{tabular}
\end{table}

\begin{figure}[!htbp]
    \centering
    \includegraphics[width=\textwidth]{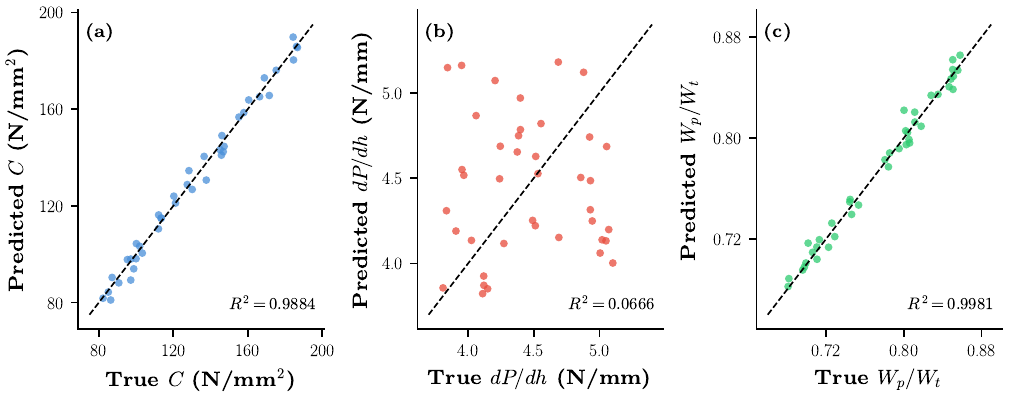}
    \caption{Surrogate model parity plots under 5-fold cross-validation for (a)~loading
    curvature ($R^2 = 0.9884$), (b)~initial unloading slope ($R^2 = 0.0666$), and (c)~plastic
    work ratio ($R^2 = 0.9981$).
    }
    \label{fig:surrogate_parity}
\end{figure}

Random forest regression achieves the highest $R^2$ for the loading curvature and the plastic work ratio and was adopted as the surrogate model, with the final models for each parameter under 5-fold cross-validation reaching $R^2 = 0.9884$ for $C$ and $R^2 = 0.9981$ for $W_p/W_t$, consistent with the parity plots in \Cref{fig:surrogate_parity}. For the initial unloading slope, however, all candidate models in \Cref{tab:surrogate_validation}, including the decision tree, Gaussian process, and neural network models, perform poorly, with held-out $R^2$ no higher than 0.18 and negative values for the MLP, SVR, and Gaussian process models. Since this limitation is shared across all model classes, it is unlikely to result from the choice of model and instead indicates that the initial unloading slope carries limited predictive information. The correlation coefficients in the lower block of the table support this interpretation. The initial unloading slope correlates only weakly with all three input properties ($|r| < 0.25$ throughout), whereas $C$ and $W_p/W_t$ correlate strongly with $n$ ($r = 0.76$ and 0.84, respectively) and with $\sigma_y$ ($r = 0.57$ and 0.68, respectively). This weak association is consistent with theoretical expectations, since $dP/dh$ at maximum depth is governed primarily by the elastic unloading contact geometry rather than by the plastic constitutive response~\cite{oliver1992improved}, and it is further corroborated by the observation that the $dP/dh$ surrogate shows no improvement with additional training data. The low $R^2$ therefore reflects a fundamental physical insensitivity of the initial unloading slope to the constitutive parameters over the training domain, not a deficiency of any particular regression model.

\noindent Despite the low $R^2$ for $dP/dh$, the strong signals from $C$ and $W_p/W_t$ compensate for its limited discriminatory information through the componentwise density ratios in \Cref{eq:posterior}. The validated surrogate therefore provides the computationally efficient forward approximation required for SDCI, while the parameter-level assessment clarifies the relative contribution of each observable to the subsequent recovery.

\FloatBarrier
\subsubsection{Prior specification}
\label{sec:prior_spec}

The prior $\pi_\Lambda(\bm\lambda)$ encodes available domain knowledge about the elastoplastic properties. In the SDCI formulation, the prior serves two functions. It defines the support of the posterior, since only property values assigned nonzero prior probability can receive nonzero posterior probability, and it determines the sampling distribution for rejection sampling. The choice of prior therefore affects both the identifiability of the posterior and the computational efficiency of the inference.
When prior knowledge of the material system is limited, as is the case when characterizing a new material or an unexplored processing condition, uniform priors over physically feasible ranges provide a conservative, non-informative starting point. For the Al-6061 system studied here, the uniform ranges $E \in [10, 210]$\,GPa, $\sigma_y \in [30, 350]$\,MPa, and $n \in [0, 0.5]$ span the values reported for AM and conventionally processed engineering materials~\cite{dao2001computational} and are deliberately broader than the handbook values expected for Al-6061 across tempers~\cite{ozturk2010influence, asm1990properties}, ensuring the prior does not artificially constrain the posterior. When the material system has been studied previously and preliminary data are available, such as when applying SDCI to a heat-treatment condition for which independent tensile test values exist, a more informed, tighter prior can be specified based on expert knowledge or reference measurements. Normal priors centered at available reference values, with variances chosen to encompass the expected range of processing-induced variability, can substantially improve sampling efficiency without sacrificing posterior coverage.

\subsubsection{Density estimation}
\label{sec:density_est}

The likelihood ratio in \Cref{eq:posterior} comprises the density of the observed parameters $\pi_\mathcal{D}$ and the prior push-forward density $\pi_{\widehat{\mathcal{Q}}}$. For most real-world datasets, neither density is available in closed form, so both must be estimated from finite samples. We estimate both densities using kernel density estimation (KDE) with Gaussian kernels and bandwidth selected according to Scott's rule, $h \propto k^{-1/(d+4)}$, which balances bias and variance for approximately Gaussian marginals. The likelihood ratio is evaluated componentwise through three independent one-dimensional density ratios, one for each of $C$, $dP/dh$, and $W_p/W_t$. This representation mitigates the curse of dimensionality associated with estimating a three-dimensional density from only $k \approx 15$ observations. When the number of measurements per condition is small, nonparametric bootstrap resamples are generated for KDE fitting of $\pi_\mathcal{D}$, thereby stabilizing the density estimates and reducing their sensitivity to individual outliers. The resulting KDEs enable numerical evaluation of the posterior density at any candidate property vector, but they do not provide a closed-form distribution from which posterior samples can be drawn directly.

\subsubsection{Posterior sampling algorithm}
\label{sec:posterior_sampling}

To convert this numerical density representation into posterior samples, we use rejection sampling. The procedure is applied componentwise, and the samples accepted for the three parameters are combined to form the joint posterior. Rejection sampling produces independent posterior samples and therefore avoids the autocorrelation and burn-in requirements of MCMC methods. Because the prior serves as the proposal distribution, no separate proposal distribution or step size must be tuned, and a fixed prior and random seed yield reproducible results. These properties make the inference straightforward to verify, report, and apply to new datasets. \Cref{alg:rejection} summarizes the procedure.
$N$ independent samples are drawn from the prior $\pi_\Lambda$, and for each sample the likelihood ratio
\begin{equation}
    r(\bm\lambda_i) = \frac{\pi_\mathcal{D}\!\left(\widehat{\mathcal{Q}}(\bm\lambda_i)\right)}
    {\pi_{\widehat{\mathcal{Q}}}\!\left(\widehat{\mathcal{Q}}(\bm\lambda_i)\right)}
    \label{eq:likelihood_ratio}
\end{equation}
is evaluated. This ratio quantifies how well the predicted parameters for candidate $\bm\lambda_i$ align with the observed data distribution relative to the prior push-forward. The ratios are normalized by $M = \max_i r(\bm\lambda_i)$, and each candidate is accepted with probability $r(\bm\lambda_i)/M$. The accepted samples form an independent approximation to the SDCI posterior $\pi_\Lambda(\bm\lambda \mid \mathcal{D})$. By enforcing agreement between the predicted and observed indentation-parameter distributions while explicitly accounting for measurement noise, SDCI attributes the remaining spread to physically meaningful material variability. The resulting posterior is therefore interpreted not as uncertainty about a single fixed property vector, but as an estimate of the heterogeneous property population sampled by the indentation measurements.

\begin{algorithm}[H]
\caption{Rejection sampling for SDCI posterior inference}
\label{alg:rejection}
\begin{algorithmic}[1]
\Require Prior $\pi_\Lambda$, surrogate $\widehat{\mathcal{Q}}$, observed data $\mathcal{D}$,
number of prior samples $N$
\State Draw $\{\bm\lambda_i\}_{i=1}^N \sim \pi_\Lambda$
\State Evaluate $\{\widehat{\mathcal{Q}}(\bm\lambda_i)\}_{i=1}^N$ via the surrogate model
\State Draw $\mathbf{z}_i \sim \mathcal{N}(\bm 0, \mathbf{I})$ and set $\tilde{\mathbf{y}}_i = \widehat{\mathcal{Q}}(\bm\lambda_i) + \bm\Sigma_\varepsilon^{1/2}\mathbf{z}_i$ for $i = 1, \ldots, N$
\State Fit $\pi_\mathcal{D}$ to $\mathcal{D}$ and $\pi_{\widehat{\mathcal{Q}}}$ to $\{\tilde{\mathbf{y}}_i\}_{i=1}^N$ via Gaussian KDE
\State Compute $r(\bm\lambda_i) = \pi_\mathcal{D}(\widehat{\mathcal{Q}}(\bm\lambda_i)) /
\pi_{\widehat{\mathcal{Q}}}(\widehat{\mathcal{Q}}(\bm\lambda_i))$ for $i = 1, \ldots, N$
\State Compute $M \leftarrow \max_i r(\bm\lambda_i)$
\For{$i = 1, \ldots, N$}
    \State Draw $u_i \sim \text{Uniform}(0,1)$
    \If{$r(\bm\lambda_i)/M \geq u_i$} Accept $\bm\lambda_i$ \Else\ Reject $\bm\lambda_i$
    \EndIf
\EndFor
\State \Return Accepted samples approximating $\pi_\Lambda(\bm\lambda \mid \mathcal{D})$
\end{algorithmic}
\end{algorithm}

Together, the validated surrogate, prior specification, density estimators, and rejection-sampling procedure provide a complete computational realization of the SDCI formulation developed in \Cref{sec:inverse_modeling}. The following section evaluates this implementation using controlled synthetic data and experimental indentation measurements.

\FloatBarrier

\section{Results}
\label{sec:results}

With the surrogate construction and validation established in \Cref{sec:surrogate}, this section evaluates the distributional recovery achieved by SDCI. A synthetic study first compares the recovered properties with exactly known reference distributions, followed by experimental validation against tensile-derived references for Al-6061 across the five heat-treatment conditions. Benchmarking against six alternative inverse methods, a three-scenario uncertainty decomposition, and ablation studies complete the assessment.

\subsection{Evaluation metrics}
\label{sec:eval_metrics}

Two complementary metrics are used throughout this section to assess the performance of all inverse methods. Both compare the recovered property distribution against a \emph{reference distribution}, whose meaning depends on the study. In the synthetic study, the reference is the known distribution from which the property samples were generated, so distributional recovery can be judged exactly. In the experimental study, the reference is the property distribution derived from independent uniaxial tensile tests on replicate specimens from the same heat-treatment~condition.
The mean absolute percentage error (MAPE) quantifies the accuracy with which the average of each property is recovered,
\begin{equation}
\text{MAPE} = \frac{1}{N} \sum_{j=1}^{N} \left| \frac{\mathbf{y}_j - \hat{\mathbf{y}}_j}{\mathbf{y}_j} \right| \times
100\,\%,
\label{eq:mape}
\end{equation}
where $\mathbf{y}_j$ is the mean property of the reference distribution for the $j$-th property, $\hat{\mathbf{y}}_j$ is the average predicted properties of the corresponding recovered posterior, and $N$ is the number of properties over which the error is averaged. MAPE provides a scale-independent, intuitively interpretable measure of mean accuracy across the three elastoplastic properties despite their different physical units.

\noindent The second metric is the KL divergence introduced in \Cref{sec:sdci_formulation} which quantifies dissimilarity between the recovered and reference distributions as a whole,
\begin{equation}
D_{\mathrm{KL}}(p \,\|\, q) = \int p(x) \log \frac{p(x)}{q(x)}\,dx,
\label{eq:kl_divergence}
\end{equation}
where $p$ denotes the reference density and $q$ denotes the comparison density, both estimated by KDE from their respective samples. In property space, $p$ is the known generating density for the synthetic study or the tensile-derived reference density $\pi_\Lambda^{\text{tensile}}$ for the experimental study, whereas $q$ is the recovered posterior density $\pi_\Lambda(\bm\lambda \mid \mathcal{D})$. In feature space, $p$ is the density of the observed parameters $\pi_\mathcal{D}$, whereas $q$ is the density obtained by propagating the recovered posterior through the forward and noise models. Values near zero indicate close distributional agreement. Thus, property-space KL divergence assesses the quality of distributional recovery, whereas feature-space KL divergence provides a data-consistency check on whether the recovered posterior reproduces the observed parameters. The two metrics are complementary in that a method can achieve low MAPE by recovering the correct mean while exhibiting high KL divergence because it misrepresents the distributional spread, which is the characteristic failure mode of standard Bayesian inference in the presence of aleatory material variability. KL divergence, being a relative-entropy measure, is dimensionless regardless of the physical units of the underlying property.

\subsection{Validation with synthetic data}
\label{sec:sim_study}

The goal of the synthetic study is to assess whether SDCI recovers a known property distribution from noisy parameter observations, under conditions where the reference distribution is exactly known and the noise level is controlled. A 120-run LHS design with maximin distance criterion was used to generate elastoplastic property triplets $(n, E, \sigma_y)$ across the surrogate training domain, and this sampled population serves as the reference distribution against which the recovery is judged. Each triplet was propagated through the trained random forest surrogate $\widehat{\mathcal{Q}}$ to produce clean parameter vectors, and zero-mean Gaussian noise with standard deviation equal to 10\pct{} of the corresponding true value was added componentwise. These noisy parameter vectors constitute the observed data from which SDCI recovers the property distribution. Note that no new FE simulations are involved at this stage; the FE model enters only through the surrogate trained in \Cref{sec:surrogate}.

\subsubsection*{SDCI recovery results}
\label{sec:sim_results}

\begin{figure}[!htbp]
    \centering
    \includegraphics[width=0.88\linewidth]{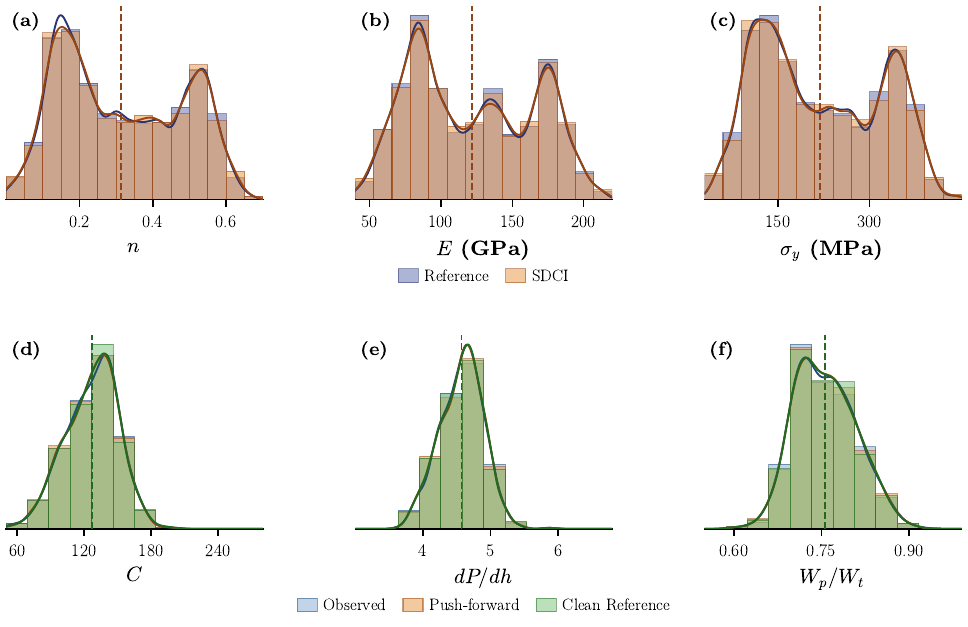}
    \caption{Simulation study results shown as histograms with fitted KDE curves. \textbf{(a--c)}~Reference (blue) and SDCI-recovered (orange) marginal distributions for strain hardening exponent~$n$, Young's modulus~$E$, and yield strength~$\sigma_{y}$. Dashed vertical lines mark the respective distribution means. \textbf{(d--f)}~Data-consistency check for observed noisy parameters (blue),
    SDCI push-forward (orange), and clean reference parameters (green) for loading curvature~$C$, initial unloading slope~$dP/dh$, and plastic work ratio~$W_{p}/W_{t}$.}
    \label{fig:sim_combined}
\end{figure}

\Cref{fig:sim_combined} presents the synthetic study results in a consolidated two-row figure. The upper row, \Cref{fig:sim_combined}(a)--(c), compares the reference and SDCI-recovered marginal distributions for the three elastoplastic properties, and the lower row, \Cref{fig:sim_combined}(d)--(f), provides the data-consistency check by overlaying the observed noisy parameters, the push-forward of the recovered posterior, and the clean reference parameters.

\noindent The recovered distributions closely track the reference for all three properties in both mean property values and distributional spread, confirming that the noise-aware SDCI formulation successfully separates the 10\pct{} measurement noise from the underlying material variability. The data-consistency check shows that the push-forward of the recovered posterior reproduces the observed noisy parameter distributions, providing further evidence that the recovered properties are physically consistent with the measurements. \Cref{tab:sim_kl_combined} quantifies these observations using the KL metric. KL divergence between the reference and recovered property distributions is 0.000 for $n$, 0.051 for $E$, and 0.612 for $\sigma_y$, and the feature-space values are all below 0.07, confirming self-consistency of the recovered posterior.

\begin{table}[htbp]
  \centering
  \caption{KL divergence summary for the synthetic study. The upper block compares the reference
  and SDCI-recovered property distributions, and the lower block reports pairwise KL values for
  the parameter distributions constituting the data-consistency check. KL divergence is a
  dimensionless quantity, so no units are listed in the column headers.}
  \label{tab:sim_kl_combined}
  \begin{tabular}{lccc}
    \toprule
     & $n$ & $E$ & $\sigma_y$ \\
    \midrule
    \multicolumn{4}{l}{\textit{Property distributions}} \\
    \textbf{Reference vs.\ SDCI-Recovered} &
    \textbf{0.000} & \textbf{0.051} & \textbf{0.612} \\
    \midrule
     & $C$ & $dP/dh$ & $W_p/W_t$ \\
    \midrule
    \multicolumn{4}{l}{\textit{Indentation parameter distributions (data-consistency check)}} \\
    Observed vs.\ Recovered push-forward  & 0.049 & 0.021 & 0.065 \\
    Reference vs.\ Recovered push-forward & 0.026 & 0.038 & 0.021 \\
    Reference vs.\ Observed            & 0.018 & 0.015 & 0.053 \\
    \bottomrule
  \end{tabular}
\end{table}

\noindent The low KL divergence values indicate that the methodology preserves both the mean and the spread of the reference distributions, which is the key distinction from deterministic inverse methods and standard Bayesian approaches. As demonstrated in \Cref{sec:scenarios}, Bayesian posteriors contract toward a point estimate as data accumulate, whereas the SDCI posterior retains distributional spread because that spread is required to match the observed data distribution under the push-forward map. The data-consistency check further supports the theoretical basis of the formulation, showing that the inversion recovers physically meaningful property information rather than fitting measurement noise.

\subsection{Experimental validation}
\label{sec:experimental}

The experimental study assesses whether SDCI, applied to real instrumented indentation measurements, infers property distributions consistent with those measured independently through destructive tensile testing. The study deliberately spans a wide range of material states so that both between-condition trends and within-condition variability can be evaluated against the tensile reference. The mechanical testing was performed and is described in a prior study~\cite{weaver2016high}.
Al-6061 in the T6 condition was obtained from Mercury Marine (Fond du Lac, WI) as a plate approximately 30\,cm~$\times$~30\,cm~$\times$~2.5\,cm. The heat treatments varied the aging temperature at five levels, the As-Received (AR) peak-aged state and aging at 204\,\textdegree C (400\,\textdegree F), 274\,\textdegree C (525\,\textdegree F), 343\,\textdegree C (650\,\textdegree F), and 413\,\textdegree C (775\,\textdegree F), each for 2~hours. Increasing the aging temperature progressively coarsens the Mg$_2$Si precipitates and lowers the strength relative to the AR condition. All aging treatments used a salt bath furnace followed by water quenching.
Uniaxial tensile testing followed ASTM~E8-13a~\cite{astmE8} using an Instron load frame (900\,kN capacity) at a strain rate of 0.005\,s$^{-1}$, with at least five replicates per condition. Instrumented indentation testing was performed using a Zwick-Roell Z2.5 Zwicki Hardness Tester with a spherical tungsten-carbide tip (6.35\,mm radius) at a crosshead speed of 0.1\,mm/min with incremental unloading and reloading cycles. Approximately 15 indentation tests per condition were performed at randomly selected locations with spacing exceeding six times the maximum contact radius.

\subsubsection{Elastoplastic property recovery}
\label{sec:experimental_mean}

\Cref{tab:combined_properties} presents the elastoplastic properties from tensile testing and SDCI recovery. The tensile results confirm the expected metallurgical trends. Yield strength decreases monotonically from 290.94\,MPa (AR) to 59.3\,MPa (775\,\textdegree F), consistent with coarsening and loss of coherency of $\text{Mg}_2\text{Si}$ precipitates. The strain hardening exponent increases from 0.04 to 0.23, reflecting the shift from precipitation-hardened to solid-solution-dominated deformation, and Young's modulus remains relatively stable, as expected for a lattice-controlled property. The SDCI-recovered properties follow these trends closely, with average percentage deviations of 3.1\pct{} for Young's modulus, 2.3\pct{} for yield strength, and 1.7\pct{} for strain hardening exponent.

\begin{table}[htbp]
\centering
\caption{Elastoplastic properties from uniaxial tensile testing and SDCI recovery (mean $\pm$
standard deviation). MAPE is computed relative to the tensile reference. The per-condition MAPE in the last column averages the three properties for each condition, whereas the overall MAPE in the last row averages each property over the five conditions.}
\begin{adjustbox}{width=\textwidth}
\begin{tabular}{clcccr}
\toprule
\textbf{Condition} & \textbf{Method} & \textbf{Young's Modulus\,(GPa)} &
\textbf{Yield Strength\,(MPa)} & \textbf{Strain Hard.\ Exp.} & \textbf{MAPE\,(\%)} \\
\midrule
\multirow{2}{*}{As-Received}
  & Tensile      & $76.5  \pm 7.1$  & $290.94 \pm 12.3$ & $0.04 \pm 0.006$  & -- \\
  & \textbf{SDCI} & $\mathbf{74.7 \pm 5.9}$ & $\mathbf{269.7 \pm 12.8}$ &
    $\mathbf{0.04 \pm 0.007}$ & \textbf{3.2} \\
\midrule
\multirow{2}{*}{400\,\textdegree F}
  & Tensile      & $79.5  \pm 19.0$ & $279.5 \pm 13.2$  & $0.04 \pm 0.001$  & -- \\
  & \textbf{SDCI} & $\mathbf{74.8 \pm 7.2}$ & $\mathbf{277.5 \pm 12.6}$ &
    $\mathbf{0.04 \pm 0.001}$ & \textbf{2.2} \\
\midrule
\multirow{2}{*}{525\,\textdegree F}
  & Tensile      & $71.7  \pm 9.3$  & $177.8 \pm 1.6$   & $0.11 \pm 0.003$  & -- \\
  & \textbf{SDCI} & $\mathbf{69.6 \pm 5.9}$ & $\mathbf{177.4 \pm 1.5}$ &
    $\mathbf{0.11 \pm 0.004}$ & \textbf{1.1} \\
\midrule
\multirow{2}{*}{650\,\textdegree F}
  & Tensile      & $77.2  \pm 12.2$ & $92.6  \pm 1.3$   & $0.20 \pm 0.01$   & -- \\
  & \textbf{SDCI} & $\mathbf{77.6 \pm 1.9}$ & $\mathbf{94.8 \pm 0.08}$ &
    $\mathbf{0.20 \pm 0.0004}$ & \textbf{1.0} \\
\midrule
\multirow{2}{*}{775\,\textdegree F}
  & Tensile      & $73.8  \pm 14.0$ & $59.3  \pm 1.8$   & $0.23 \pm 0.01$   & -- \\
  & \textbf{SDCI} & $\mathbf{70.9 \pm 3.9}$ & $\mathbf{58.9 \pm 1.7}$ &
    $\mathbf{0.21 \pm 0.008}$ & \textbf{4.4} \\
\midrule
\multicolumn{2}{c}{\textbf{Overall MAPE\,(SDCI)}}
  & \textbf{3.1\pct} & \textbf{2.3\pct} & \textbf{1.7\pct} & -- \\
\bottomrule
\end{tabular}
\end{adjustbox}
\label{tab:combined_properties}
\end{table}

\begin{figure}[p]
    \centering
    \includegraphics[width=\linewidth,height=0.85\textheight,keepaspectratio]{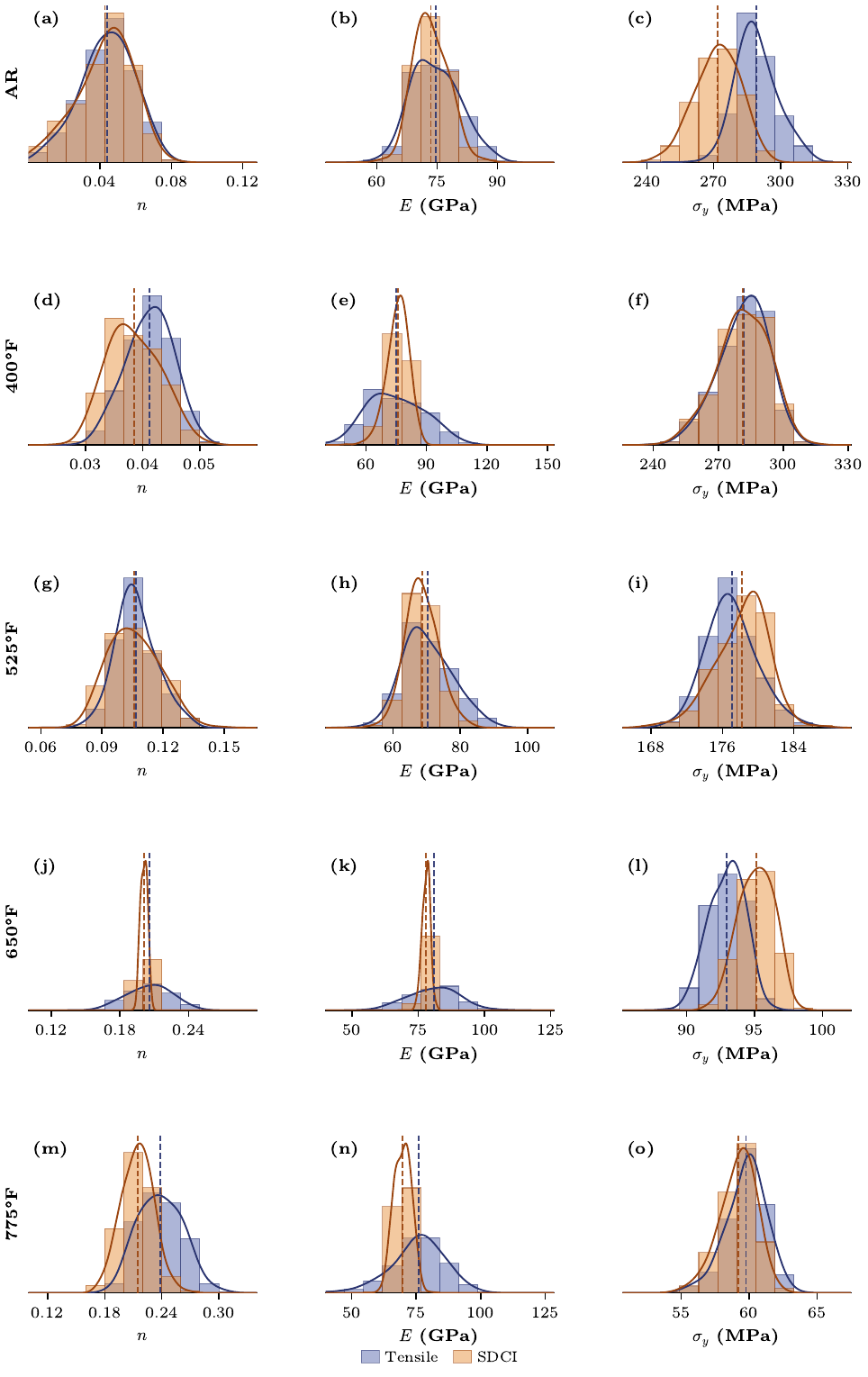}
    \caption{Experimental validation showing tensile-derived (blue) and SDCI-recovered (orange) elastoplastic property distributions across all five heat-treatment conditions. Each row
    corresponds to one condition (top to bottom AR, 400\,\textdegree F, 525\,\textdegree F,
    650\,\textdegree F, 775\,\textdegree F), and the columns show strain hardening exponent $n$, Young's modulus $E$, and yield strength $\sigma_y$. Dashed vertical lines mark the respective
    means.}
    \label{fig:exp_all_conditions}
\end{figure}

\Cref{fig:exp_all_conditions} presents the distributional comparison for all five heat-treatment conditions in a single multi-panel figure. Each row corresponds to one condition (top to bottom AR, 400\,\textdegree F, 525\,\textdegree F, 650\,\textdegree F, and 775\,\textdegree F), and the columns show the recovered distributions for $n$, $E$, and $\sigma_y$ against the tensile reference. The distributional agreement is strong for the AR, 400\,\textdegree F, and 525\,\textdegree F conditions, where all three properties show close overlap in both location and spread. At 650\,\textdegree F and 775\,\textdegree F the gap in yield strength widens. These two conditions produce very narrow tensile reference distributions (standard deviations of 1.3\,MPa and 1.8\,MPa) that are difficult to reproduce from noisier indentation data, and fundamental differences between the multiaxial indentation and uniaxial tensile stress states become more pronounced at extreme precipitate coarsening. Despite these discrepancies, the recovered mean values remain accurate at all conditions. The effects of prior specification and data scarcity on these two conditions are discussed in \Cref{sec:behavior}.

Across the five heat-treatment conditions, the methodology distinguishes between-condition variability, capturing the overall decrease in yield strength, the increase in strain hardening exponent, and the relative stability of Young's modulus with increasing aging temperature. The recovered distributions also preserve within-condition variability. For the 525\,\textdegree F condition, yield strength standard deviations of 1.6\,MPa (tensile) and 1.5\,MPa (SDCI) confirm that the methodology neither inflates nor collapses the recovered spread. The distributional recovery quality is also physically interpretable, with conditions producing moderate property variability showing the lowest KL divergence and the conditions aged at the highest temperatures showing elevated values that are associated with differences in measurement physics.

\Cref{tab:kl_all_exp} summarizes the KL divergence results. The first three conditions (AR, 400\,\textdegree F, and 525\,\textdegree F) exhibit property-space KL values consistently below 0.30. The elevated KL values at 650\,\textdegree F and 775\,\textdegree F can be attributed to two factors. First, the tensile-derived yield strengths exhibit very low variability at these two aging temperatures, with standard deviations of 1.3\,MPa and 1.8\,MPa, respectively. Because these estimates are based on only five tensile measurements per condition, the resulting narrow reference distributions may be sensitive to the limited sample size and are difficult to reproduce from the noisier indentation data. Second, indentation and uniaxial tension sample fundamentally different deformation fields, since the multiaxial stress state beneath the indenter constrains plastic flow differently than the uniaxial state in a tensile specimen~\cite{tabor2000hardness}. The recovered mean values nevertheless remain accurate under both conditions, with MAPE values of 1.0\pct{} and 4.4\pct{} at 650\,\textdegree F and 775\,\textdegree F, respectively. Thus, the elevated KL values likely reflect differences in measurement physics and the limited tensile sample size rather than a failure of the SDCI inversion.

\begin{table}[htbp]
  \centering
  \caption{KL divergence results for the experimental validation. The property-distribution
  columns compare the tensile-derived reference distributions with the SDCI-recovered
  distributions, while the parameter push-forward columns compare the observed indentation-parameter distributions with the push-forward of the recovered posterior.}
  \label{tab:kl_all_exp}
  \begin{tabular}{lcccccc}
    \toprule
    & \multicolumn{3}{c}{\textit{Property distributions}} &
      \multicolumn{3}{c}{\textit{Parameter push-forward}} \\
    \cmidrule(lr){2-4}\cmidrule(lr){5-7}
    Condition & $n$ & $E$ & $\sigma_y$ & $C$ & $dP/dh$ & $W_p/W_t$ \\
    \midrule
    \textbf{AR}
      & 0.246 & 0.297 & 0.078 & 0.638 & 0.397 & 0.794 \\
    \textbf{400\,\textdegree F}
      & 0.142 & 0.242 & 0.047 & 1.311 & 0.640 & 2.284 \\
    \textbf{525\,\textdegree F}
      & 0.141 & 0.078 & 0.158 & 1.976 & 1.544 & 1.128 \\
    650\,\textdegree F  & 0.672 & 0.176 & 0.805 & 1.150 & 0.889 & 0.730 \\
    775\,\textdegree F  & 1.028 & 1.792 & 0.104 & 1.257 & 0.580 & 0.947 \\
    \bottomrule
  \end{tabular}
\end{table}

\subsection{Comparison with alternative inverse methods}
\label{sec:method_comparison}

We benchmark SDCI against six alternative inverse methods trained on the same 200 FE simulations, comprising (1)~Bayesian inference via adaptive Metropolis--Hastings MCMC~\cite{fernandez2018estimating}, (2)~a multilayer perceptron (MLP)~\cite{lu2020extraction}, (3)~a fully connected residual neural network (ResNet-FC)~\cite{jeong2022deep}, (4)~the dimensional analysis correlations of Dao et al.~\cite{dao2001computational}, (5)~degree-3 polynomial regression with Ridge regularization, and (6)~random forest regression on the inverse mapping. For deterministic methods, the predicted distribution is the empirical distribution of point estimates obtained by applying the inverse model to each observed parameter vector.

\subsubsection*{Synthetic study comparison}

\begin{figure}[p]
    \centering
    \includegraphics[width=\linewidth,height=0.85\textheight,keepaspectratio]{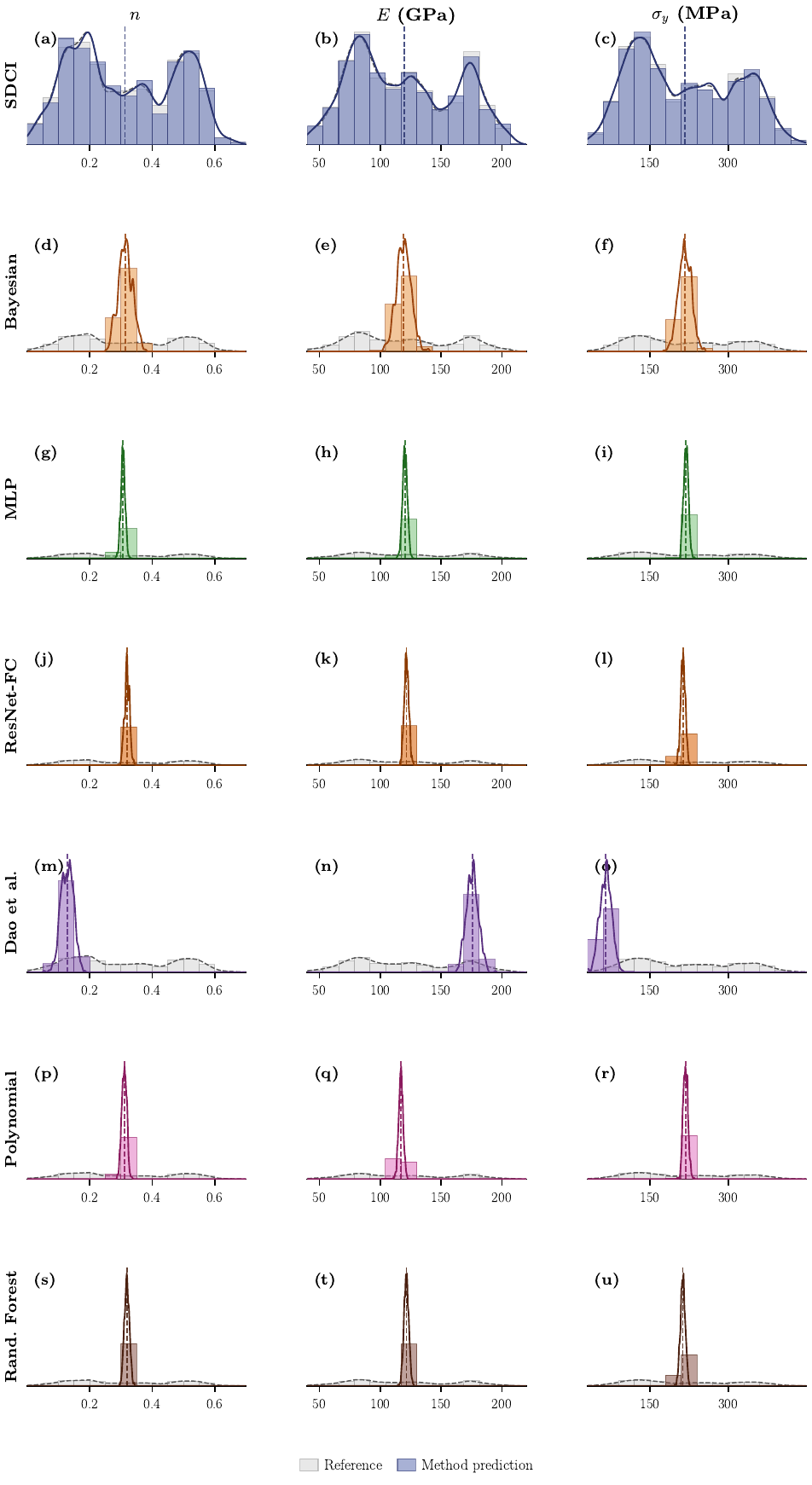}
    \caption{Per-method comparison of recovered elastoplastic property distributions against the reference (grey), presented as histograms with fitted KDE curves. Each row corresponds to one inverse method (SDCI, Bayesian, MLP, ResNet-FC, Dao~et~al., Polynomial, Rand.\ Forest), and the
    columns show strain hardening exponent~$n$, Young's modulus~$E$, and yield strength~$\sigma_{y}$ for the simulation study.}
    \label{fig:sim_kde_overlay}
\end{figure}

\Cref{fig:sim_kde_overlay} shows the per-method histogram and KDE comparison for the synthetic benchmark, with all seven predicted distributions plotted against the reference. SDCI is the only method whose predicted distribution covers the full support and approximate shape of the reference for all three properties. Bayesian inference exhibits substantially higher KL divergence for $E$ and $\sigma_y$ because, as the posterior concentrates around the maximum likelihood estimate, the recovered distribution becomes far narrower than the reference, confirming the posterior-contraction failure that the uncertainty decomposition in \Cref{sec:scenarios} analyzes in detail. Deterministic methods (MLP, ResNet-FC, Polynomial, Random Forest) collapse to narrow distributions that reflect noise structure rather than material variability. Dao et al.\ shows the largest divergence, with a KL divergence of 23.70 for $E$ and 22.32 for $\sigma_y$, reflecting the limited generalizability of its dimensional analysis correlations to the broad property space of the synthetic study.

\subsubsection*{Experimental comparison}

\begin{figure}[!htbp]
    \centering
    \includegraphics[width=\linewidth]{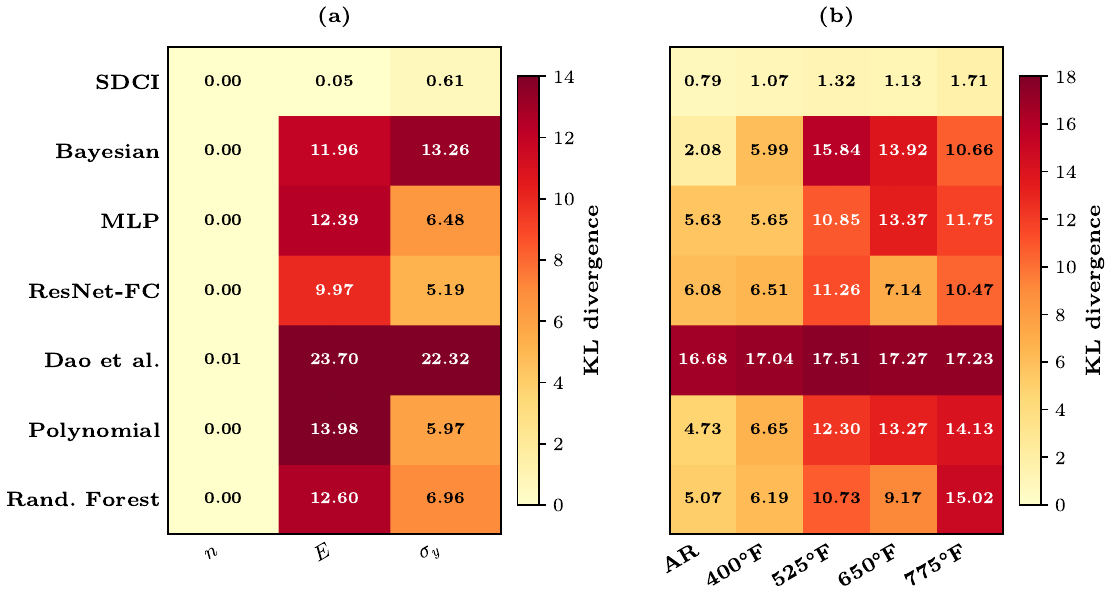}
    \caption{KL divergence heatmaps across all seven inverse methods.
    \textbf{(a)}~Simulation study, showing KL divergence against the reference for each property.
    \textbf{(b)}~Experimental study, showing mean KL divergence averaged across $n$, $E$, and $\sigma_y$ per heat-treatment condition.}
    \label{fig:heatmaps}
\end{figure}

\Cref{fig:heatmaps} presents the KL divergence heatmaps for the synthetic and experimental benchmarks side by side. In the synthetic study, SDCI achieves the lowest KL divergence for $E$ and $\sigma_y$, with values of 0.051 and 0.612, respectively, and recovers $n$ with a KL divergence of 0.000, as do most of the comparison methods. Bayesian inference exhibits substantially higher KL divergence for $E$ and $\sigma_y$ (11.96 and 13.26, respectively) due to posterior contraction, and the deterministic methods show KL divergence values of 6 to 14 for $E$ and $\sigma_y$. Dao et al.\ shows the largest divergence, again reflecting the limited generalizability of its correlations across the broad property space.

\noindent In the experimental study, SDCI achieves the lowest mean KL divergence at every heat-treatment condition, with values ranging from 0.79 for AR to 1.71 at 775\,\textdegree F. The advantage of SDCI is most pronounced at the intermediate conditions of 400\,\textdegree F and 525\,\textdegree F, where Bayesian inference yields KL divergence values of 5.99 and 15.84, respectively. Bayesian inference performs relatively better for AR, with a mean KL divergence of 2.08, because the broader property distributions at this condition reduce the relative penalty associated with posterior contraction. However, its performance degrades significantly as the reference distributions narrow with increasing aging temperature. For most conditions, the deterministic methods yield mean KL divergence values between 5 and 11, whereas the method of Dao et al.\ yields values of approximately 16 to 17 across all five conditions. These results indicate that its dimensional-analysis correlations do not generalize reliably across the broad range of material states examined here, underscoring the need for methods intended to transfer to more complex manufacturing settings such as AM.

\subsection{Uncertainty decomposition of SDCI and standard Bayesian inference}
\label{sec:scenarios}

\begin{figure}[!htbp]
    \centering
    \includegraphics[width=\linewidth]{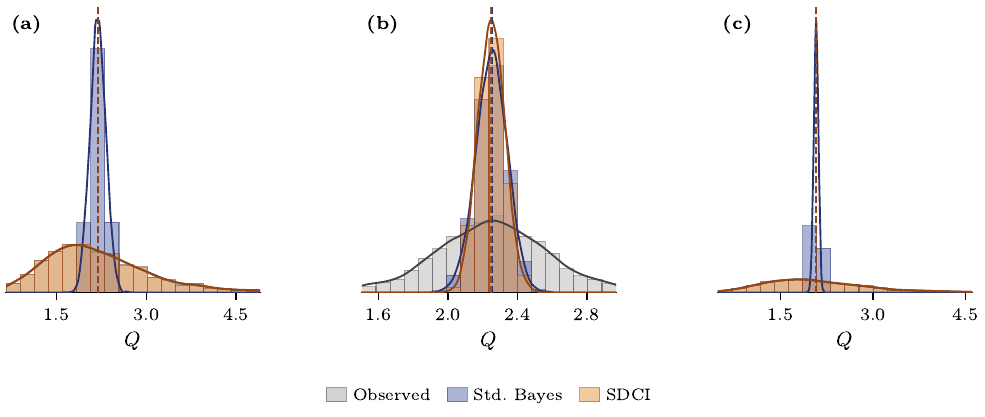}
    \caption{Uncertainty decomposition across three scenarios ($p = 1$ measurement channel), presented as histograms with fitted KDE curves.
    \textbf{(a)}~Scenario~A (input variability only, $\sigma_\varepsilon = 0$).
    \textbf{(b)}~Scenario~B (noise only).
    \textbf{(c)}~Scenario~C (both sources).
    Grey denotes observed, blue the SB push-forward, and orange the SDCI push-forward.}
    \label{fig:uncertainty_decomp}
\end{figure}

To examine how SDCI separates aleatory input variability from epistemic measurement noise, three controlled uncertainty scenarios are considered using the scalar forward model $Q(\lambda) = \lambda^2$ with $\lambda \sim \mathcal{N}(1.5, 0.32^2)$ and noise $\sigma_\varepsilon = 0.1$. Scenario~A (\emph{input variability only}) draws $\lambda$ from the population with no noise added, Scenario~B (\emph{noise only}) fixes $\lambda$ at $\lambda^* = 1.5$ and adds noise, and Scenario~C (\emph{both}) draws $\lambda$ from the population and adds noise. \Cref{fig:uncertainty_decomp} summarizes the results for the $p = 1$ measurement channel case.

In Scenario~A, SDCI correctly identifies $\hat{\sigma}_\varepsilon = 0$ and recovers the input distribution, whereas SB erroneously infers $\hat{\sigma}_\varepsilon = 0.291$ by misattributing input-driven spread as measurement noise. In Scenario~C, SB overestimates noise by nearly three times ($\hat{\sigma}_\varepsilon = 0.281$) while SDCI recovers $\hat{\sigma}_\varepsilon = 0.153$, substantially closer to the true $\sigma_\varepsilon = 0.1$. It is noted that fixing $\hat{\sigma}_\varepsilon = 0$ reduces SDCI to the noise-free data-consistent formulation previously applied by the authors to additively manufactured stainless steel~\cite{olabiyi2024characterization}. The results of Scenario~C indicate that this formulation is insufficient for experimental indentation data, since it attributes the entire observed spread, including the measurement contribution, to material variability. With five measurement channels ($p = 5$), SB contraction is amplified ($\hat{\sigma}_\varepsilon = 0.198$) and the push-forward diverges more visibly from the observed distribution, while SDCI's push-forward ($\hat{\sigma}_\varepsilon = 0.150$) remains well-aligned, confirming that the SDCI advantage strengthens as data accumulate.
In manufactured materials with inherent site-to-site heterogeneity, including AM components, physically real property variability contains an aleatory component that persists regardless of how many indentations are performed. Standard Bayesian inference would converge toward a single property estimate as the measurement campaign expands, mischaracterizing the physically real property distribution required for material allowable development, and this failure worsens with more data because additional observations provide stronger evidence for posterior contraction. SDCI maintains distributional spread at all data volumes, providing the statistically grounded property distributions that qualification and certification require.

\subsection{Summary of ablation studies}
\label{sec:ablation_summary}

Detailed ablation results are provided in Section~S1 of the Supplementary Material. Three operational factors are examined one at a time, namely noise level ($\sigma_\varepsilon/\bar{y}$ from 0\pct{} to 25\pct), prior width (scaling factor from 0.5 to 2.0), and sample size ($k$ from 10 to 500).

\textbf{Noise sensitivity.} The KL divergence for the strain hardening exponent $n$ remains of order $10^{-5}$ across the full (0 to 25)\pct{} noise range, indicating that the recovery of $n$ is insensitive to measurement noise. Young's modulus $E$ and yield strength $\sigma_y$ show higher absolute KL values (approximately 0.36 to 0.40 and 0.71 to 0.82, respectively) but likewise show no systematic deterioration with noise level. This behavior indicates that the dominant source of recovery difficulty is the limited discriminating power of the indentation feature space, as evidenced by the weak $dP/dh$ correlation in \Cref{tab:surrogate_validation}, rather than measurement~noise.

\textbf{Prior sensitivity.} Widening the prior beyond the baseline (scale factor $> 1.0$) causes a modest, monotonically increasing KL that remains practically acceptable through scale factor 1.5. Narrowing the prior is more consequential, since at scale factor 0.5 prior truncation of the posterior support causes KL values for $E$ and $\sigma_y$ to rise sharply above 10. This asymmetric sensitivity to the prior width motivates the use of conservative, broad priors in practice and confirms that the informative-prior option in \Cref{sec:prior_spec} should be applied with care to avoid prior misspecification.

\textbf{Sample size sensitivity.} The recovery of all three properties improves rapidly as the number of observations increases. The KL divergence for $n$ falls below 0.1 by approximately $k=40$ and below 0.05 by approximately $k=60$, and it approaches zero between $k=100$ and $k=150$. Young's modulus and yield strength show their steepest improvement over the same interval, followed by diminishing gains beyond approximately $k=150$. The elevated KL values in the small-sample regime indicate that the limited number of measurements is an important constraint on distributional recovery, although the absolute experimental values also depend on the condition-specific property distributions and priors.

\section{Discussion}
\label{sec:discussion}

\subsection{Effect of aging temperature on property distributions}
\label{sec:materials_insight}

The tensile and \methodname{} results in \Cref{tab:combined_properties} also allow the aging response of Al-6061 to be examined at the level of the property distributions rather than only the mean values. For the AR and 400\,\textdegree F conditions, the standard deviation of the yield strength is approximately 12 to 13\,MPa in both the tensile and the recovered distributions. At 525\,\textdegree F and higher aging temperatures, the tensile standard deviation decreases to approximately 1.3 to 1.8\,MPa, and the \methodname{} estimate of 1.5\,MPa at 525\,\textdegree F reproduces this reduction. This behavior is consistent with the change in the strengthening mechanism across the heat-treatment conditions. In the peak-aged condition, the strength is controlled by fine, shearable $\beta''$ precipitates whose number density and size depend on the local solute content and thermal history, and adjacent regions of the plate may therefore differ in flow stress. With increasing aging temperature, these precipitates coarsen into semi-coherent and incoherent Mg$_2$Si particles that are bypassed by dislocations. The precipitation contribution to the strength then decreases, and the remaining strength is provided primarily by the aluminum matrix and the solid solution, which vary considerably less between locations~\cite{edwards1998precipitation, marioara2006post, buha2007secondary}. The increase in the hardening exponent from 0.04 to 0.23 is associated with the same transition, since bypassed particles leave dislocation loops that promote work hardening, whereas sheared precipitates do not. These results indicate that the heat treatment reduces not only the mean yield strength but also its site-to-site variability by almost an order of magnitude, an observation that cannot be obtained from a process--property map based on mean values alone.

With respect to Young's modulus, the tensile standard deviations range from 7 to 19\,GPa and show no systematic dependence on aging temperature, whereas the recovered standard deviations range from 2 to 7\,GPa. The elastic modulus of aluminum is governed by the crystal lattice and is largely insensitive to the precipitate state, while the elastic slope measured in a tensile test is sensitive to specimen alignment and extensometry. It is therefore likely that a portion of the tensile modulus scatter is attributable to measurement error rather than to material variability, which is consistent with the narrower recovered modulus distributions observed for every condition.

The present results may also be compared with those of Fernandez-Zelaia et al.~\cite{fernandez2018estimating}, who applied Bayesian calibration to indentation stress--strain curves from the same Al-6061 dataset~\cite{weaver2016high} for the 400\,\textdegree F and 525\,\textdegree F conditions, reported in that study as 205\,\textdegree C and 274\,\textdegree C. In that work, the initial yield stress was well identified, whereas the hardening parameters remained diffuse, which the authors attributed to the small plastic strains generated beneath the indenter. In the present work, the hardening exponent is the most accurately recovered property, with an average deviation of 1.7\pct{} from the tensile values. Two factors account for this difference. First, the loading curvature $C$ and the plastic work ratio $W_p/W_t$ are integrated measures of the plastic response over the entire loading segment and are strongly correlated with $n$ across the simulation design domain (\Cref{tab:surrogate_validation}), so they carry more information on hardening than the initial portion of the indentation stress--strain curve. Second, the hardening coefficient in \Cref{eq:constitutive} is fixed by $E$ and $\sigma_y$, so $n$ is the only free hardening parameter, whereas the independent coefficient $K$ and exponent $n$ of the constitutive form used by Fernandez-Zelaia et al.~\cite{fernandez2018estimating} may compensate for one another and describe the same indentation response.

\subsection{Effect of prior specification and data scarcity}
\label{sec:behavior}

For the 650\,\textdegree F and 775\,\textdegree F conditions, the recovered mean properties agree closely with the tensile values, but the recovered distributions are narrower than the tensile references (\Cref{fig:exp_all_conditions,tab:kl_all_exp}). Two aspects of the inference contribute to this behavior, namely the specification of the prior and the limited number of measurements available for each condition, and their effect is amplified by the small material variability of these two conditions.

\textit{Prior specification.} In the \methodname{} formulation, the prior defines the support of the posterior, since the density ratio in \Cref{eq:posterior} reweights the prior but cannot assign probability to property values that lie outside the prior support (\Cref{sec:prior_spec}). Consequently, when the prior bounds are narrower than the range of property values present in the tested material, the recovered distribution is truncated, and the posterior samples accumulate near the boundary of the prior support instead of spreading over the range implied by the observations. The prior-width study in Section~S1.3 of the Supplementary Material demonstrates this effect, where narrowing the prior to half of its baseline width increases the KL divergence for $E$ and $\sigma_y$ to values above 10. Tighter, condition-specific priors improve the sampling efficiency, but their bounds should be verified against the expected property range, particularly for conditions with low variability, in which the posterior already concentrates within a narrow region. In \methodname{}, the prior is therefore not only a computational device but also a modeling choice that directly influences the inferred property distributions.

\textit{Data scarcity.} The second contribution arises from the limited number of measurements for each condition. Each heat-treatment condition was characterized with approximately 15 indentations and five tensile specimens. For five specimens, the 95\pct{} confidence interval on a sample standard deviation spans approximately 0.6 to 2.9 times the sample value, so the tensile standard deviation of 1.3\,MPa at 650\,\textdegree F is consistent with a true standard deviation between approximately 0.8 and 3.7\,MPa. For 15 indentations, the corresponding interval is approximately 0.7 to 1.6 times the sample value, and the tails of the parameter distribution are represented by only a few measurements. The sample-size study summarized in \Cref{sec:ablation_summary} also places $k = 15$ within the range where the KL divergence for $E$ and $\sigma_y$ is still decreasing rapidly. Both the reference and the recovered standard deviations are therefore uncertain by a factor of approximately two in these conditions, and part of the observed disagreement is attributable to sampling error in both datasets.

\textit{Material variability and measurement noise.} The influence of data scarcity is amplified by the small material variability at the two highest aging temperatures, for which the tensile coefficient of variation of the yield strength is 1.4\pct{} at 650\,\textdegree F. Under these conditions, the material contribution in \Cref{eq:variance_split} is small relative to the measurement noise, and the inversion must estimate the material variance as the difference between two quantities of similar magnitude. With 15 observations, the kernel density estimate of the measured parameters is sensitive to the bandwidth and to a few extreme measurements, and small errors in this estimate produce large relative errors in the material contribution, which tend to drive it toward zero. The push-forward of the recovered distribution nevertheless reproduces the measured parameters reasonably well for these conditions, with feature-space KL divergence values of 0.58 to 1.26 (\Cref{tab:kl_all_exp}), as expected when most of the parameter scatter is attributed to measurement noise. In addition, tensile testing introduces scatter through specimen preparation, alignment, and extensometry that does not decrease with aging, so the non-material portion of the tensile reference spread becomes larger as the material spread decreases. The two techniques also probe different material volumes under different stress states, since indentation samples a small, constrained volume under multiaxial loading, whereas the tensile test averages over the gauge section under uniaxial~loading~\cite{tabor2000hardness}.

\textit{Implications for lower-bound property values.} The practical implication of these effects is illustrated in \Cref{tab:design_values}, which reports an illustrative lower-bound yield strength computed as the 5th percentile of each distribution under a normal approximation. For the 400\,\textdegree F, 525\,\textdegree F, and 775\,\textdegree F conditions, the \methodname{} and tensile values agree within approximately 1\,MPa. For the AR condition, the \methodname{} value is 22\,MPa lower than the tensile value because the recovered mean is 7.3\pct{} below the tensile mean, which is a conservative result. For the 650\,\textdegree F condition, the \methodname{} value is 4.2\,MPa (4.6\pct) higher than the tensile value because of the narrower recovered distribution, which is non-conservative. Therefore, when the material variability approaches the measurement noise level, the recovered mean remains reliable, but lower-bound values should be derived only after the prior bounds have been verified and a sufficient number of indentations has been collected.

\begin{table}[!htbp]
\centering
\caption{Illustrative lower-bound yield strength, $\sigma_y^{(5)} = \bar{\sigma}_y - 1.645\,s_{\sigma_y}$, computed from the means and standard deviations in \Cref{tab:combined_properties} under a normal approximation. The difference is the \methodname{} value minus the tensile value, and a positive difference indicates a non-conservative estimate.}
\label{tab:design_values}
\begin{tabular}{lccc}
\toprule
Condition & Tensile $\sigma_y^{(5)}$ (MPa) & \methodname{} $\sigma_y^{(5)}$ (MPa) & Difference (MPa) \\
\midrule
AR                  & 270.7 & 248.6 & $-22.1$ \\
400\,\textdegree F  & 257.8 & 256.8 & $-1.0$ \\
525\,\textdegree F  & 175.2 & 174.9 & $-0.3$ \\
650\,\textdegree F  & 90.5  & 94.7  & $+4.2$ \\
775\,\textdegree F  & 56.3  & 56.1  & $-0.2$ \\
\bottomrule
\end{tabular}
\end{table}

\section{Conclusions}
\label{sec:conclusions}

This work develops and validates stochastic data-consistent inversion (SDCI) as a rapid, minimally destructive approach for characterizing elastoplastic property distributions from instrumented indentation data. The evaluation includes synthetic studies with known reference distributions, experimental validation on Al-6061 under five heat-treatment conditions, benchmarking against six alternative inverse methods, a three-scenario uncertainty decomposition, and the ablation studies detailed in the Supplementary Material.
In the synthetic study, SDCI recovers the full property distributions with KL divergences of 0.000, 0.051, and 0.612 for $n$, $E$, and $\sigma_y$, respectively, under 10\pct{} noise, substantially lower than those obtained by all comparison methods for $E$ and $\sigma_y$. Bayesian inference yields KL divergences of 11.96 and 13.26 for $E$ and $\sigma_y$, respectively, because of posterior contraction, while the deterministic methods exhibit similar noise-driven distributional collapse. In the experimental study, SDCI yields average MAPE values of 3.1\pct, 2.3\pct, and 1.7\pct{} for Young's modulus, yield strength, and strain hardening exponent, respectively. The recovered distributions are consistent with the tensile references (KL $< 0.30$) for three of the five heat-treatment conditions. The experimental KL heatmap further shows that SDCI achieves the lowest divergence among all methods at each condition, with values an order of magnitude lower than those of Bayesian inference at the highest aging temperatures.

The uncertainty decomposition showed that standard Bayesian inference systematically underestimates property spread when aleatory material variability is present, and this limitation becomes more pronounced as the amount of data increases. By contrast, SDCI preserves distributional information associated with physical microstructural heterogeneity by construction. The ablation studies demonstrate robustness to changes in noise level, moderate robustness to prior width unless the prior truncates the posterior support, and reliable recovery with approximately 100 to 150 observations, particularly for $E$ and $\sigma_y$.

The recovered distributions further indicate that aging reduces both the mean yield strength of Al-6061 and its site-to-site variability, the latter by almost an order of magnitude between the AR and 775\,\textdegree F conditions, which is consistent with the transition from shearable to bypassed precipitates. For the 650\,\textdegree F and 775\,\textdegree F conditions, the recovered distributions were narrower than the tensile references. This behavior is attributed to the specification of the prior and to the limited number of indentations per condition, and it resulted in a non-conservative illustrative lower-bound yield strength at 650\,\textdegree F.

With respect to the characterization time, once the FE simulations and surrogate training had been completed, the distributional assessment of all five heat-treatment conditions was performed within a single working day using SDCI, compared with the weeks required for conventional tensile testing. The minimally destructive nature of indentation enables the characterization of finished components, prototype builds, and specimens with gradient microstructures, all of which are especially relevant to AM, where geometric complexity and build-level heterogeneity can make conventional testing particularly constrained. Although the present experimental validation uses thermally processed Al-6061 rather than AM specimens, the ability of SDCI to recover the property distributions produced by different processing conditions under controlled settings establishes a foundation for direct application to AM builds. The distributions recovered by SDCI provide the type of statistical information needed for qualification and certification, and generating such information efficiently across processing conditions is an important step toward defensible material-allowable development. Future work will extend the methodology to the direct characterization of AM builds across combinations of process parameters, explore integration with active learning for sequential experimental design, and examine surrogate transferability to other material systems.

\section*{CRediT authorship contribution statement}
\textbf{Ridwan Olabiyi:} Conceptualization, Methodology, Software, Formal analysis, Investigation, Visualization, Writing -- original draft.
\textbf{Jordan Weaver:} Resources, Investigation, Data curation, Writing -- review and editing.
\textbf{Patxi Fernandez-Zelaia:} Methodology, Writing -- review and editing, Funding acquisition.
\textbf{Ashif Iquebal:} Conceptualization, Methodology, Supervision, Funding acquisition, Writing -- review and editing.

\section*{Declaration of competing interest}
The authors declare that they have no known competing financial interests or personal relationships that could have appeared to influence the work reported in this paper.

\section*{Data availability}
The data and code that support the findings of this study are available from the corresponding author upon reasonable request. Upon acceptance, the authors will deposit the research data and computational code in a public Zenodo repository with a permanent DOI.

\section*{Supplementary material}
Supplementary material associated with this article contains the ablation studies on noise level, prior width, and sample size (Section~S1).

\section*{Funding}
The contribution of P.F.Z.\ was supported by the U.S.\ Department of Energy, Advanced Materials and Manufacturing Technologies Office (AMMTO) [contract number DE-AC05-00OR22725 with UT-Battelle, LLC].

\section*{Acknowledgements}
Certain commercial equipment, instruments, software, or materials are identified in this paper in order to specify the experimental and computational procedures adequately. Such identification is not intended to imply recommendation or endorsement by the National Institute of Standards and Technology, nor is it intended to imply that the materials or equipment identified are necessarily the best available for the purpose.

This manuscript has been authored by UT-Battelle, LLC under Contract No.\ DE-AC05-00OR22725 with the U.S.\ Department of Energy. The United States Government retains and the publisher, by accepting the article for publication, acknowledges that the United States Government retains a non-exclusive, paid-up, irrevocable, world-wide license to publish or reproduce the published form of this manuscript, or allow others to do so, for United States Government purposes. The Department of Energy will provide public access to these results of federally sponsored research in accordance with the DOE Public Access Plan (\url{http://energy.gov/downloads/doe-public-access-plan}).

\section*{Declaration of generative AI and AI-assisted technologies in the manuscript preparation process}
During the preparation of this work the authors used Claude (Anthropic) in order to edit language and format the \LaTeX{} source. After using this tool, the authors reviewed and edited the content as needed and take full responsibility for the content of the published article.

\FloatBarrier
\bibliographystyle{elsarticle-num}
\bibliography{references}

@article{oliver1992improved,
  title={An improved technique for determining hardness and elastic modulus using load and displacement sensing indentation experiments},
  author={Oliver, Warren Carl and Pharr, George Mathews},
  journal={Journal of materials research},
  volume={7},
  number={6},
  pages={1564--1583},
  year={1992},
  publisher={Cambridge University Press}
}

@article{dao2001computational,
  title={Computational modeling of the forward and reverse problems in instrumented sharp indentation},
  author={Dao, M and Chollacoop, N v and Van Vliet, KJ and Venkatesh, TA and Suresh, SJAM},
  journal={Acta materialia},
  volume={49},
  number={19},
  pages={3899--3918},
  year={2001},
  publisher={Elsevier}
}

@book{tabor2000hardness,
  title={The hardness of metals},
  author={Tabor, David},
  year={2000},
  publisher={Oxford university press}
}

@article{lu2020extraction,
  title={Extraction of mechanical properties of materials through deep learning from instrumented indentation},
  author={Lu, Lu and Dao, Ming and Kumar, Punit and Ramamurty, Upadrasta and Karniadakis, George Em and Suresh, Subra},
  journal={Proceedings of the National Academy of Sciences},
  volume={117},
  number={13},
  pages={7052--7062},
  year={2020},
  publisher={National Acad Sciences}
}

@article{fernandez2018estimating,
  title={Estimating mechanical properties from spherical indentation using Bayesian approaches},
  author={Fernandez-Zelaia, Patxi and Joseph, V Roshan and Kalidindi, Surya R and Melkote, Shreyes N},
  journal={Materials \& Design},
  volume={147},
  pages={92--105},
  year={2018},
  publisher={Elsevier}
}

@inproceedings{dordlofva2017qualification,
  title={Qualification challenges with additive manufacturing in space applications},
  author={Dordlofva, Christo and T{\"o}rlind, Peter},
  booktitle={2017 International Solid Freeform Fabrication Symposium},
  year={2017},
  organization={University of Texas at Austin}
}

@article{seifi2016overview,
  title={Overview of materials qualification needs for metal additive manufacturing},
  author={Seifi, Mohsen and Salem, Ayman and Beuth, Jack and Harrysson, Ola and Lewandowski, John J},
  journal={Jom},
  volume={68},
  number={3},
  pages={747--764},
  year={2016},
  publisher={Springer}
}

@article{butler2018combining,
  title={Combining push-forward measures and {B}ayes' rule to construct consistent solutions to stochastic inverse problems},
  author={Butler, T and Jakeman, J and Wildey, Tim},
  journal={SIAM Journal on Scientific Computing},
  volume={40},
  number={2},
  pages={A984--A1011},
  year={2018},
  publisher={SIAM}
}

@article{weaver2016high,
  title={High throughput exploration of process-property linkages in Al-6061 using instrumented spherical microindentation and microstructurally graded samples},
  author={Weaver, Jordan S and Khosravani, Ali and Castillo, Andrew and Kalidindi, Surya R},
  journal={Integrating Materials and Manufacturing Innovation},
  volume={5},
  number={1},
  pages={192--211},
  year={2016},
  publisher={Springer}
}

@article{ghanbari2022improvement,
  title={An improvement in data interpretation to estimate residual stresses and mechanical properties using instrumented indentation: a comparison between machine learning and Kriging model},
  author={Ghanbari, S Salmani and Mahmoudi, AH},
  journal={Engineering Applications of Artificial Intelligence},
  volume={114},
  pages={105186},
  year={2022},
  publisher={Elsevier}
}

@article{lee2019investigation,
  title={An investigation of nanomechanical properties of materials using nanoindentation and artificial neural network},
  author={Lee, Hyuk and Huen, Wai Yeong and Vimonsatit, Vanissorn and Mendis, Priyan},
  journal={Scientific reports},
  volume={9},
  number={1},
  pages={13189},
  year={2019},
  publisher={Nature Publishing Group UK London}
}

@article{park2023deep,
  title={Deep learning based nanoindentation method for evaluating mechanical properties of polymers},
  author={Park, Soowan and Marimuthu, Karuppasamy Pandian and Han, Giyeol and Lee, Hyungyil},
  journal={International Journal of Mechanical Sciences},
  volume={246},
  pages={108162},
  year={2023},
  publisher={Elsevier}
}

@article{jeong2022deep,
  title={Deep learning-based indentation plastometry in anisotropic materials},
  author={Jeong, Kyeongjae and Lee, Kyungyul and Lee, Siwhan and Kang, Sung-Gyu and Jung, Jinwook and Lee, Hyukjae and Kwak, Nojun and Kwon, Dongil and Han, Heung Nam},
  journal={International Journal of Plasticity},
  volume={157},
  pages={103403},
  year={2022},
  publisher={Elsevier}
}

@article{wang2021bayesian,
  title={A Bayesian inverse approach to measure the anisotropic plasticity properties of materials using spherical indentation experiment},
  author={Wang, Mingzhi and Gao, Libo and Cao, Ke and Wu, Jianjun and Wang, Weidong},
  journal={Measurement},
  volume={171},
  pages={108812},
  year={2021},
  publisher={Elsevier}
}

@article{wang2021inverse,
  title={An inverse method for measuring elastoplastic properties of metallic materials using Bayesian model and residual imprint from spherical indentation},
  author={Wang, Mingzhi and Wang, Weidong},
  journal={Materials},
  volume={14},
  number={23},
  pages={7105},
  year={2021},
  publisher={MDPI}
}

@article{salzbrenner2017high,
  title={High-throughput stochastic tensile performance of additively manufactured stainless steel},
  author={Salzbrenner, Bradley C and Rodelas, Jeffrey M and Madison, Jonathan D and Jared, Bradley H and Swiler, Laura P and Shen, Yu-Lin and Boyce, Brad L},
  journal={Journal of Materials Processing Technology},
  volume={241},
  pages={1--12},
  year={2017},
  publisher={Elsevier}
}

@article{kalidindi2008determination,
  title={Determination of the effective zero-point and the extraction of spherical nanoindentation stress--strain curves},
  author={Kalidindi, Surya R and Pathak, Siddhartha},
  journal={Acta Materialia},
  volume={56},
  number={14},
  pages={3523--3532},
  year={2008},
  publisher={Elsevier}
}

@article{oliver2004measurement,
  title={Measurement of hardness and elastic modulus by instrumented indentation: Advances in understanding and refinements to methodology},
  author={Oliver, Warren C and Pharr, Georges M},
  journal={Journal of materials research},
  volume={19},
  number={1},
  pages={3--20},
  year={2004},
  publisher={Cambridge University Press}
}

@article{tran2021solving,
  title={Solving stochastic inverse problems for property--structure linkages using data-consistent inversion and machine learning},
  author={Tran, Anh and Wildey, Tim},
  journal={JOM},
  volume={73},
  number={1},
  pages={72--89},
  year={2021},
  publisher={Springer}
}

@inproceedings{olabiyi2024characterization,
  title={Characterization of Elastoplastic Properties of Additively Manufactured Specimens From Indentation Data Using Stochastic Inverse Modeling},
  author={Olabiyi, Ridwan and Weaver, Jordan and Iquebal, Ashif},
  booktitle={International Manufacturing Science and Engineering Conference},
  volume={88100},
  pages={V001T01A048},
  year={2024},
  organization={American Society of Mechanical Engineers}
}

@article{ozturk2010influence,
  title={Influence of aging treatment on mechanical properties of 6061 aluminum alloy},
  author={Ozturk, Fahrettin and Sisman, Ali and Toros, Serkan and Kilic, Suleyman and Picu, R Catalin},
  journal={Materials \& Design},
  volume={31},
  number={2},
  pages={972--975},
  year={2010},
  publisher={Elsevier}
}

@article{buha2007secondary,
  title={Secondary precipitation in an Al--Mg--Si--Cu alloy},
  author={Buha, Jovan and Lumley, Roger N and Crosky, Andrej G},
  journal={Acta Materialia},
  volume={55},
  number={9},
  pages={3015--3024},
  year={2007},
  publisher={Elsevier}
}

@article{edwards1998precipitation,
  title={The precipitation sequence in Al--Mg--Si alloys},
  author={Edwards, GA and Stiller, K and Dunlop, GL and Couper, MJ},
  journal={Acta Materialia},
  volume={46},
  number={11},
  pages={3893--3904},
  year={1998},
  publisher={Elsevier}
}

@article{marioara2006post,
  title={Post-$\beta$'' phases and their influence on microstructure and hardness in 6xxx Al--Mg--Si alloys},
  author={Marioara, Calin D and Andersen, Sigmund J and Jansen, John and Zandbergen, Henny W},
  journal={Journal of Materials Science},
  volume={41},
  number={2},
  pages={471--478},
  year={2006},
  publisher={Springer}
}

@article{frazier2014metal,
  title={Metal additive manufacturing: a review},
  author={Frazier, William E},
  journal={Journal of Materials Engineering and performance},
  volume={23},
  number={6},
  pages={1917--1928},
  year={2014},
  publisher={Springer}
}

@book{fischer2002new,
  author    = {Fischer-Cripps, Anthony C.},
  title     = {Nanoindentation},
  series    = {Mechanical Engineering Series},
  year      = {2002},
  publisher = {Springer},
  address   = {New York},
  isbn      = {0-387-95394-9}
}

@article{lewandowski2016metal,
  title={Metal additive manufacturing: a review of mechanical properties},
  author={Lewandowski, John J and Seifi, Mohsen},
  journal={Annual Review of Materials Research},
  volume={46},
  pages={151--186},
  year={2016},
  publisher={Annual Reviews}
}

@article{seifi2017progress,
  author  = {Seifi, Mohsen and Gorelik, Michael and Waller, Jess and Hrabe, Nikolas and Shamsaei, Nima and Daniewicz, Steve and Lewandowski, John J.},
  title   = {Progress Towards Metal Additive Manufacturing Standardization to Support Qualification and Certification},
  journal = {JOM},
  volume  = {69},
  number  = {3},
  pages   = {439--455},
  year    = {2017}
}

@article{gorelik2017additive,
  author  = {Gorelik, Michael},
  title   = {Additive manufacturing in the context of structural integrity},
  journal = {International Journal of Fatigue},
  volume  = {94},
  pages   = {168--177},
  year    = {2017}
}

@book{mmpds2022,
  author    = {{Battelle Memorial Institute}},
  title     = {Metallic Materials Properties Development and Standardization ({MMPDS}-17)},
  publisher = {Battelle Memorial Institute},
  address   = {Columbus, OH},
  year      = {2022}
}

@article{pathak2015spherical,
  author  = {Pathak, Siddhartha and Kalidindi, Surya R.},
  title   = {Spherical nanoindentation stress--strain curves},
  journal = {Materials Science and Engineering: R: Reports},
  volume  = {91},
  pages   = {1--36},
  year    = {2015}
}

@article{cheng2004scaling,
  author  = {Cheng, Yang-Tse and Cheng, Che-Min},
  title   = {Scaling, dimensional analysis, and indentation measurements},
  journal = {Materials Science and Engineering: R: Reports},
  volume  = {44},
  number  = {4-5},
  pages   = {91--149},
  year    = {2004}
}

@book{asm1990properties,
  author    = {{ASM Handbook Committee}},
  title     = {Properties and Selection: Nonferrous Alloys and Special-Purpose Materials},
  series    = {ASM Handbook},
  volume    = {2},
  publisher = {ASM International},
  address   = {Materials Park, OH},
  year      = {1990}
}

@manual{astmE8,
  title        = {Standard Test Methods for Tension Testing of Metallic Materials},
  organization = {ASTM International},
  address      = {West Conshohocken, PA, USA},
  note         = {ASTM E8/E8M-13a},
  year         = {2013}
}

@article{weaver2021demonstration,
  title={Demonstration of a laser powder bed fusion combinatorial sample for high-throughput microstructure and indentation characterization},
  author={Weaver, Jordan S. and Pintar, Adam L. and Beauchamp, Carlos and Joress, Howie and Moon, Kil-Won and Phan, Thien Q.},
  journal={Materials \& Design},
  volume={209},
  pages={109969},
  year={2021},
  doi={10.1016/j.matdes.2021.109969}
}

@article{weaver2016mechanical,
  title={Mechanical characterization of {Ti-6Al-4V} titanium alloy at multiple length scales using spherical indentation stress-strain measurements},
  author={Weaver, Jordan S. and Kalidindi, Surya R.},
  journal={Materials \& Design},
  volume={111},
  pages={463--472},
  year={2016},
  doi={10.1016/j.matdes.2016.09.016}
}

@article{marimuthu2023physics,
  title={Physics-informed neural networks for spherical indentation problems},
  author={Marimuthu, Karuppasamy Pandian and Lee, Hyungyil},
  journal={Materials \& Design},
  volume={236},
  pages={112494},
  year={2023},
  doi={10.1016/j.matdes.2023.112494}
}

@article{goto2020inverse,
  title={Inverse estimation approach for elastoplastic properties using the load-displacement curve and pile-up topography of a single {Berkovich} indentation},
  author={Goto, Kazuya and Watanabe, Ikumu and Ohmura, Takahito},
  journal={Materials \& Design},
  volume={194},
  pages={108925},
  year={2020},
  doi={10.1016/j.matdes.2020.108925}
}

@article{chernyavsky2023machine,
  title={Machine learning for additive manufacturing: Predicting materials characteristics and their uncertainty},
  author={Chernyavsky, Dmitry and Kononenko, Denys Y. and Han, Jun Hee and Kim, Hwi Jun and van den Brink, Jeroen and Kosiba, Konrad},
  journal={Materials \& Design},
  volume={227},
  pages={111699},
  year={2023},
  doi={10.1016/j.matdes.2023.111699}
}

\end{document}


\begin{frontmatter}

\title{Supplementary material for ``Accelerating elastoplastic property characterization under manufacturing-induced variability through stochastic inverse modeling of indentation data''}

\author[asu]{Ridwan Olabiyi\corref{cor1}}
\ead{rolabiyi@asu.edu}
\author[nist]{Jordan Weaver}
\author[ornl]{Patxi Fernandez-Zelaia}
\author[asu]{Ashif Iquebal}

\cortext[cor1]{Corresponding author.}

\affiliation[asu]{organization={School of Computing and Augmented Intelligence, Arizona State University},
            addressline={699 S Mill Ave},
            city={Tempe},
            postcode={85281},
            state={AZ},
            country={USA}}

\affiliation[nist]{organization={National Institute of Standards and Technology},
            addressline={100 Bureau Drive},
            city={Gaithersburg},
            postcode={20899},
            state={MD},
            country={USA}}

\affiliation[ornl]{organization={Oak Ridge National Laboratory},
            addressline={1 Bethel Valley Road},
            city={Oak Ridge},
            postcode={37831},
            state={TN},
            country={USA}}

\end{frontmatter}

\section{Ablation studies}
\label{app:ablation}

This supplement examines the operating characteristics of SDCI beyond the single baseline configuration used in the synthetic validation study of the main manuscript. The objective is not only to determine whether recovery succeeds under that configuration, but also to identify which modeling and experimental choices govern recovery quality. Three factors are varied independently. This includes the magnitude of the measurement noise, the width of the prior distribution, and the number of observed indentation responses. These factors correspond, respectively, to instrument quality, the amount of reliable prior knowledge available for a new material system, and the experimental effort devoted to each heat-treatment condition.

\subsection{Ablation design and evaluation protocol}
\label{app:ablation_design}

The ablations follow a one-factor-at-a-time design based on the synthetic study in Section~\mSecSynth{} of the main manuscript. The reference property distribution, trained surrogate model, density-estimation procedure, and rejection-sampling implementation are retained while one factor is varied and the others are held at their baseline settings. The baseline configuration consists of 120 observations, componentwise Gaussian measurement noise with a standard deviation equal to 10\pct{} of the corresponding clean parameter value, and the uniform property priors defined in Section~\mSecPrior{} of the main manuscript. This controlled design isolates the marginal effect of each factor and prevents changes in one setting from being confounded with changes in another.
Recovery quality is measured separately for $n$, $E$, and $\sigma_y$ using the property-space KL divergence defined in Eq.~(\mEqKL{}) of the main manuscript. For each property, the reference and recovered marginal densities are estimated from their respective samples using the same KDE procedure. A value near zero indicates that the recovered density reproduces both the location and spread of the reference distribution, larger values indicate disagreement in the density shape, support, or relative concentration of probability mass. Each setting is evaluated over five independent realizations. Because each realization regenerates the observations and the measurement noise, the absolute KL divergence values vary between runs and differ from the single realization reported in Table~\mTabSim{} of the main manuscript, and the ablation results are therefore interpreted through their trends across settings.

The tested settings are summarized as follows. Noise levels of 0\pct, 5\pct, 10\pct, 15\pct, 20\pct, and 25\pct{} are considered. Prior scale factors of 0.50, 0.75, 1.00, 1.25, 1.50, and 2.00 are applied about the center of each baseline prior, where a factor below one contracts the admissible property range and a factor above one expands it. The expanded priors were restricted to positive values of $E$, $\sigma_y$, and $n$, so that no physically inadmissible property values were proposed as candidates. Finally, the sample size is varied over $k \in \{10,20,40,60,80,100,150,200,300,500\}$. The one-factor-at-a-time design does not quantify interactions among noise, prior width, and sample size, rather, it provides interpretable first-order guidance and identifies the settings at which each individual factor becomes limiting.

\begin{figure}[!htbp]
    \centering
    \includegraphics[width=\textwidth,trim=0 0 0 12,clip]{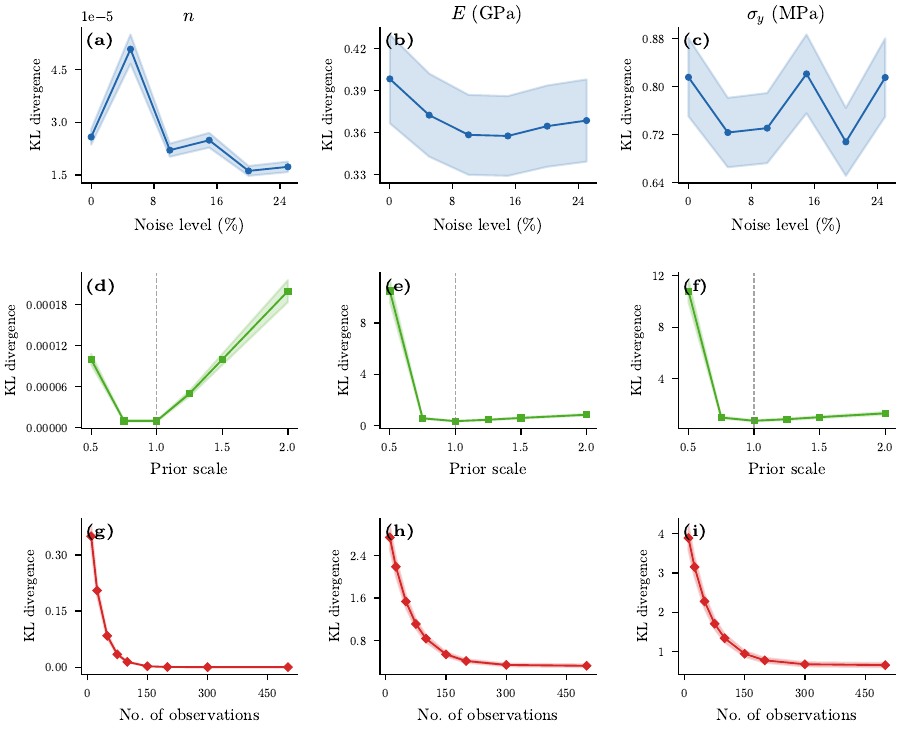}
    \caption{Composite ablation results for the three recovered properties. The top row shows
    KL divergence as the noise level increases, the middle row shows sensitivity to
    prior width, and the bottom row shows convergence with the number of observations. Markers show the mean across five independent realizations, and shaded bands show $\pm 1$ standard deviation. Dashed vertical lines in the prior panels mark the baseline prior scale factor of~1.0.}
    \label{fig:ablation_summary_app}
\end{figure}

\subsection{Noise sensitivity}
\label{app:noise}

The noise ablation evaluates the ability of SDCI to separate measurement-induced scatter from the variability of the underlying property population. At each tested level, independent zero-mean Gaussian noise is added componentwise to the clean surrogate predictions, with its standard deviation expressed as a percentage of the corresponding parameter value. The reference property distribution, $k=120$ observations, and baseline prior are held fixed. Thus, any systematic increase in KL divergence would indicate that increasing measurement noise is being incorrectly transferred into the recovered property distribution or is obscuring the information needed for inversion.
The top row of \Cref{fig:ablation_summary_app} shows no such systematic deterioration over the (0 to 25)\pct{} range. For $n$, the mean KL divergence remains of order $10^{-5}$ at every noise level. The small nonmonotonic fluctuations and overlapping uncertainty bands are negligible relative to the scale of the other properties. This stability is consistent with the strong correlations of $C$ and $W_p/W_t$ with $n$ in Table~\mTabSurr{} of the main manuscript; these two accurately modeled parameters provide sufficient information to preserve the strain-hardening distribution even when the observations are substantially perturbed.

The KL divergences for $E$ and $\sigma_y$ are larger in absolute terms but remain within bounded ranges as the noise increases. The mean KL divergence for $E$ stays approximately between 0.36 and 0.40, while that for $\sigma_y$ remains approximately between 0.71 and 0.82. Neither curve increases monotonically, and the variation across noise levels is comparable to the variation among repeated realizations. The absence of a noise-dependent trend indicates that, within the tested range, recovery is limited more by the information content and identifiability of the indentation parameters than by the imposed measurement noise. In particular, $dP/dh$ has weak correlations with all three properties and low surrogate predictability, whereas $C$ and $W_p/W_t$ are much more informative for $n$ and $\sigma_y$. Young's modulus is therefore the most weakly constrained by the available set of parameters, and the remaining KL divergence cannot be removed simply by reducing measurement noise.

The noise ablation has two practical implications for the application of SDCI. First, SDCI remains stable at noise levels above the 10\pct{} baseline used in the principal synthetic study, suggesting that moderate instrument noise does not automatically translate into inflated property variability when the noise model is specified consistently. Second, improving the recovery of $E$ and $\sigma_y$ is more likely to require additional mechanically informative observables, improved unloading descriptors, or complementary measurements than a marginal reduction in sensor noise. This conclusion is limited to the zero-mean Gaussian noise model examined here, in which an independent error is added to each extracted parameter. Systematic calibration bias, heteroscedastic errors, or correlated parameter errors may produce different behavior and should be assessed when such error structures are present experimentally.

\subsection{Prior sensitivity}
\label{app:prior}

The prior-width ablation examines how strongly the recovered distributions depend on the admissible property ranges. For each property, the width of the baseline prior is multiplied by a common scale factor while its center is held fixed. Scale factors of 0.50 and 0.75 therefore represent increasingly informative but potentially restrictive priors, the factor 1.00 reproduces the baseline setting, and factors above 1.00 represent progressively more conservative priors. The observation set and 10\pct{} noise level are held at their baseline settings so that the resulting changes can be attributed to prior specification.
The middle row of \Cref{fig:ablation_summary_app} reveals a pronounced asymmetry between contracting and expanding the prior. At a scale factor of 0.50, the KL divergences for both $E$ and $\sigma_y$ exceed 10. Increasing the scale factor to 0.75 reduces both values below 1, showing that the severe degradation is concentrated at the most restrictive prior setting. The sharp increase at 0.50 occurs because the contracted prior excludes portions of the property values required to reproduce the reference distribution. Since the SDCI posterior is absolutely continuous with respect to the prior, probability mass cannot be recovered in any region assigned zero prior density. No amount of agreement in feature space can compensate for excluded property support; the posterior is forced to accumulate within the remaining interval and consequently misrepresents the reference~distribution.

At the baseline scale factor of 1.00, the KL divergence is approximately 0.4 for $E$ and 0.5 for $\sigma_y$. Expanding the prior produces only gradual degradation, since the KL divergence for $E$ remains below approximately 1 through a scale factor of 2.0, while that for $\sigma_y$ rises gradually to approximately 1.2. A broader prior assigns probability to a larger volume of property space, including regions that are weakly supported by the observations. This increases the burden on the density-ratio estimate and rejection sampler and can reduce the concentration and sampling efficiency of the recovered distribution, but it does not impose the irreversible support error caused by an overly narrow prior. The KL divergence for $n$ remains below approximately $2\times10^{-4}$ across the full sweep, further demonstrating that its recovery is strongly informed by the indentation parameters over the tested prior ranges.
Based on the prior study, a conservative specification strategy is recommended, in which prior bounds are broad enough to contain the complete plausible property population, including processing-induced tails, rather than being centered tightly on a handbook mean or a small preliminary dataset. When informative priors are used, sensitivity should be checked by expanding and contracting their ranges and examining whether the posterior accumulates near a boundary. A large improvement after widening the prior, or substantial posterior mass at a prior limit, indicates possible truncation. Within this study, moderate expansion is less damaging than moderate contraction, so uncertainty about the appropriate bounds should generally be resolved in favor of additional support, subject to the validity range of the surrogate forward model.

\subsection{Sample size sensitivity}
\label{app:sample}

The sample-size ablation quantifies the value of collecting additional indentation measurements under a fixed heat-treatment condition. For each value of $k$, a dataset of the specified size is generated using the same reference property distribution, 10\pct{} noise model, and baseline prior. Repeating the recovery five times at each size separates the average convergence trend from variability caused by the particular observations included in a finite sample. Because the observed density $\pi_\mathcal{D}$ is estimated nonparametrically, this ablation tests both the information gained from additional measurements and the stabilization of the KDE used in the density ratio.
Recovery of $n$ improves rapidly over the first 100 observations. Its mean KL divergence decreases from approximately 0.35 at $k=10$ to approximately 0.08 at $k=40$, falls below 0.05 by approximately $k=60$, and approaches zero between $k=100$ and $k=150$. The rapid convergence of $n$ follows from its strong and redundant representation in $C$ and $W_p/W_t$; once the observed densities of these informative parameters are adequately resolved, additional measurements provide little further improvement.

For Young's modulus and yield strength, a clearer sample-limited regime is observed. For $E$, the mean KL divergence decreases from approximately 2.8 at $k=10$ to 1.5 near $k=40$, falls below 1 between approximately $k=60$ and $k=80$, and reaches roughly 0.4 by $k=150$. For $\sigma_y$, the corresponding decrease is from approximately 4.0 at $k=10$ to 2.3 near $k=40$, approximately 1.2 at $k=100$, and below 1 by $k=150$. Beyond approximately 150 observations, both curves continue to improve, but the incremental reduction per added measurement is smaller. At $k=500$, the KL divergences are approximately 0.2 for $E$ and 0.6 for $\sigma_y$. The uncertainty bands also contract with increasing $k$, indicating that larger datasets improve both expected recovery accuracy and repeatability across measurement~campaigns.

The experimental studies use $k=15$ indentation measurements per heat-treatment condition, placing them between the first two settings of this ablation and within the region of greatest sample-size sensitivity. The ablation therefore indicates that density-shape estimates at this sample size should be interpreted more cautiously than recovered means and broad processing trends. The absolute experimental KL divergences in Table~\mTabKLexp{} of the main manuscript are lower than the small-sample synthetic values for several conditions because they also depend on the condition-specific density shapes, prior coverage, and parameter distributions. Nevertheless, both analyses identify the limited number of measurements as an important contributor to uncertainty in distributional recovery. When the primary objective is screening many combinations of process parameters, 15 measurements offer a practical compromise between throughput and distributional precision. When accurate tail behavior or material-allowable estimation is required, the present results support collecting on the order of (100 to 150) indentations per condition, particularly for $E$ and $\sigma_y$, provided that spatial sampling is designed to represent the relevant material heterogeneity.

\subsection{Combined interpretation and practical guidance}
\label{app:ablation_guidance}

When the three ablations are considered together, each factor is found to limit the recovery through a different mechanism. Increasing zero-mean measurement noise within the tested range has little systematic effect because the noise-aware inversion does not automatically interpret measurement noise as material variability. Prior misspecification is more consequential since a prior that excludes plausible property values creates an unrecoverable support error, whereas a moderately broad prior primarily reduces efficiency and produces only gradual degradation. Sample size controls the fidelity with which the observed parameter density can be estimated and is therefore the dominant experimental limitation when only a small number of indentations are available.

These findings suggest a practical order of priorities for new applications of SDCI. The surrogate domain and prior should first be chosen broadly enough to contain all physically plausible properties. The measurement-noise model should then be calibrated from instrument repeatability or replicate tests so that measurement noise is represented at the parameter level. Finally, the number of indentations should be selected according to the intended decision. Small campaigns may be adequate for estimating mean trends and the strongly identifiable strain-hardening distribution, whereas more demanding distributional or allowable-focused analyses require substantially larger samples. Because the present ablations vary one factor at a time, future studies should examine joint regimes such as small samples combined with high noise or a misspecified noise model, which may expose interactions not represented in \Cref{fig:ablation_summary_app}.